\documentclass[journal]{IEEEtran}

\usepackage{cite}
\usepackage[colorlinks=true,linkcolor=blue,citecolor=blue,urlcolor=black]{hyperref}

\usepackage{graphicx}
\ifCLASSINFOpdf
\else
\fi
\usepackage{amsmath}
\usepackage{amsthm}
\usepackage{amssymb}
\usepackage{bbm}
\usepackage{multirow}

\newtheorem{thm}{Theorem}
\newtheorem{lemma}{Lemma}

\def\thickhline{\noalign{\hrule height 1.5pt}}
\def\midhline{\noalign{\hrule height 1.0pt}}
\usepackage[ruled,vlined]{algorithm2e}
\usepackage{tabularx}
\newcolumntype{Y}{>{\centering\arraybackslash}X}
\usepackage{xcolor}
\definecolor{grn}{RGB}{9, 156, 76}
\usepackage{threeparttable}
\begin{document}
\title{PSD: Pairwise Signed-Digit Encoding Framework for Mitigating Errors in OR-Approximated SRAM-Based Digital Compute-in-Memory}

\author{Jiing-Ping~Wang,~\IEEEmembership{Student Member,~IEEE,}
        and An-Yeu (Andy) Wu,~\IEEEmembership{Fellow,~IEEE}
        \thanks{Jiing-Ping Wang and An-Yeu (Andy) Wu are with the Graduate Institute of Electronics Engineering, National Taiwan University, Taipei, Taiwan (e-mail: benwang@access.ee.ntu.edu.tw; andywu@ntu.edu.tw). This work was supported by the National Science and Technology Council of Taiwan under Grants NSTC 114-2218-E-002-032-MBK and 112-2628-E-A49-021-MY3.}
}

%



\bstctlcite{BSTcontrol}

\maketitle

\IEEEpeerreviewmaketitle

\begin{abstract}
Although SRAM-based digital compute-in-memory (DCIM) is promising for energy-efficient neural-network inference, its reduction adder tree incurs significant hardware overhead. OR-based approximate reduction can improve summation efficiency with simple logic; however, it also introduces severe approximation error when neighboring operands have overlapping nonzero digits. This work proposes pairwise signed-digit (PSD) encoding, a training-free, encoding-based approach for OR-approximated DCIM that mitigates this error without requiring gradient-based retraining, weight updates, or model-specific hardware search, while preserving the hardware advantage of OR-based reduction. Two types of PSD are developed: 1) lossless PSD, which minimizes digit overlap while preserving exact representability, and 2) lossy PSD, which removes unavoidable overlap through a controlled encoding loss. Fundamental structural properties of pairwise signed-digit conversion are established, together with analytical error bounds and expected-error characterizations. Hardware-friendly bit-serial realizations are developed for low-overhead streaming operation. Experimental results on representative CNN, Transformer, and language models show that PSD preserves model performance substantially better than prior encoding-based work and, despite requiring no retraining, achieves accuracy competitive with a representative retraining-based approach. Hardware synthesis results further show that the proposed PSD encoders incur only modest encoding logic overhead relative to the reduction tree and bit cells. By eliminating the auxiliary circuitry required by prior encoding-based work, PSD achieves lower overall area and power than both the exact baseline and prior work.

\end{abstract}


\vspace{-1.5mm}


\vspace{-0.5\baselineskip}
\section{Introduction}
\IEEEPARstart{N}{eural} network models \cite{resnet,deit,deit3,attention,llama} have achieved state-of-the-art performance in a wide range of domains. However, their high computational cost and memory-access demand hinder deployment on energy-constrained platforms such as edge devices. This challenge has driven the development of specialized hardware accelerators \cite{da1,da2,da3,da4,da5,da6} for efficient neural-network inference.

A major remaining bottleneck in these accelerators is data movement. Under the conventional von Neumann architecture, large volumes of weights and activations must be repeatedly transferred between memory and compute units, incurring significant energy overhead. To alleviate this bottleneck, recent studies have focused on compute-in-memory (CIM), which performs computation close to or within the memory array and thereby reduces data movement.

\begin{figure}[t!]
    \centering
    \includegraphics[width=0.9\linewidth]{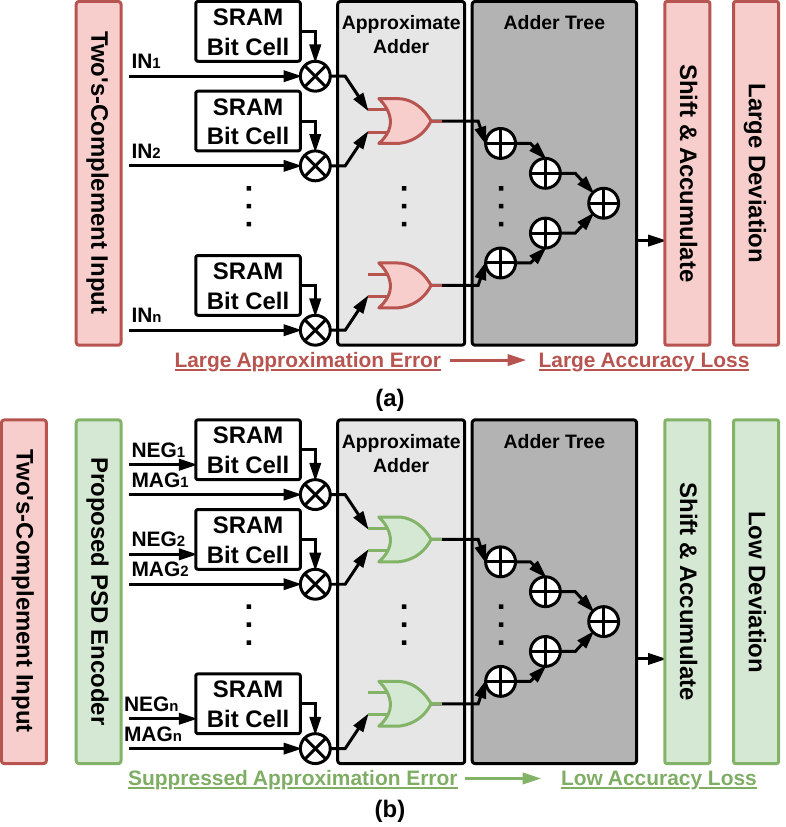}
    \vspace{-4mm}
    \caption{(a) Conventional two's-complement input with OR-approximated reduction leads to large accuracy loss. (b) Proposed method mitigates approximation error by pairwise signed-digit (PSD) encoding.}
    \label{fig:feature}
    \vspace{2mm}
\end{figure}

Analog compute-in-memory (ACIM) \cite{acim1,acim2,acim3,acim4} can achieve high energy efficiency, but its accuracy is sensitive to analog nonidealities such as process, voltage, and temperature (PVT) variation and the precision of the analog-to-digital converter (ADC). On the other hand, digital compute-in-memory (DCIM) \cite{dcim2,dcim3,dcim4,dcim5,dcim6,dcim7,dcim8,dcim9,dcim10} has emerged as a more robust alternative. It retains the robustness of digital computation while still benefiting from reduced data movement. This robustness, however, comes with non-negligible digital reduction overhead. In particular, the exact adder tree becomes a major efficiency bottleneck in DCIM.

To reduce this overhead, recent studies \cite{approx1,approx2,LSAC,BASER,Heter,SAE} have explored approximate computing for DCIM. By replacing the full adders (FAs) in the reduction tree with approximate circuits, the hardware efficiency of DCIM can be improved substantially. Among these approaches, OR-based approximation is particularly attractive because of its simple logic and aggressive area/power savings. However, it also introduces severe approximation error when neighboring operands contain overlapping nonzero digits. Most prior works \cite{approx1,approx2,LSAC,BASER,Heter} address this problem through retraining or mapping. These strategies often require laborious optimization and become less practical for larger models. In contrast, Lin et al. \cite{SAE} introduce a sparsity-aware encoding (SAE) before the DCIM macro to directly suppress the approximation error; nevertheless, its design is tailored to specific model architectures. As a result, the potential of encoding-based error mitigation for OR-approximated DCIM remains underexplored.

Extending our preliminary work~\cite{PSD_AICAS2026}, this paper develops a pairwise signed-digit (PSD) framework for OR-approximated DCIM, as shown in Fig.~\ref{fig:feature}. Rather than relying on model-level retraining or architecture-specific encoding, the proposed method directly exploits the pairwise structure of operand representations to mitigate approximation error while preserving the hardware advantage of OR-based reduction. To support practical deployment, the proposed encoding is further reformulated into hardware-friendly bit-serial realizations for DCIM-oriented streaming operation.

The main contributions of this work are as follows:
\begin{enumerate}
    \item We propose a pairwise signed-digit (PSD) encoding framework for mitigating OR-approximation error in DCIM. Unlike prior encoding-based mitigation methods, the proposed method directly exploits pairwise operand structure to suppress approximation error while preserving the benefit of OR-based reduction.
    \item We develop two complementary PSD variants, namely, lossless PSD and lossy PSD with complementary accuracy behavior across model families. Lossless PSD minimizes overlapping nonzero digits while preserving exact representability, whereas lossy PSD removes unavoidable overlap at the cost of controlled encoding loss.
    \item We establish fundamental structural properties of pairwise signed-digit conversion, including the optimality property and the minimum-collision guarantee. Based on these results, we further derive analytical error bounds and expected-error characterizations for OR-approximated DCIM with and without PSD encoding.
    \item We develop hardware-friendly bit-serial realizations of the proposed encoders to enable low-overhead streaming operation. The proposed schemes are validated through analytical study, neural-network-level evaluations, and hardware synthesis, and shown to achieve more favorable hardware efficiency than prior encoding-based work under a controlled DCIM-oriented implementation flow.
\end{enumerate}

The remainder of this paper is organized as follows. Section~\ref{sec:3} presents the challenges of SRAM-based DCIM and discusses the gap between prior work and encoding-based mitigation. Section~\ref{sec:4} establishes the theoretical foundations and core components of the proposed method. Section~\ref{sec:5} describes the proposed PSD encoding scheme, including both lossless and lossy variants, and analyzes the necessity of pairwise consideration. Section~\ref{sec:6} characterizes the approximation error through analytical derivation and empirical validation. Section~\ref{sec:7} presents hardware-friendly bit-serial realizations of the proposed encoders and reports the corresponding hardware synthesis results. Section~\ref{sec:8} evaluates the proposed schemes at the neural-network level against several encoding schemes and a representative retraining-based approach, and investigates the source of the CNN-specific degradation. Finally, Section~\ref{sec:9} concludes this paper.
\section{Challenges in SRAM-Based DCIM: Approximate Adders and Encoding-Based Error Mitigation} \label{sec:3}
\subsection{SRAM-Based Digital Compute-in-Memory (DCIM)}

SRAM-based digital compute-in-memory (DCIM) is a promising approach for matrix multiplication. It performs the multiplication of inputs and weights close to the memory array, i.e., within the SRAM macro, and accumulates the resulting partial products using digital reduction logic. Compared with analog CIM, DCIM is attractive because it reduces data movement while preserving the robustness and accuracy of digital computation. However, the reduction logic, mainly composed of adder trees, becomes a major implementation bottleneck and can substantially degrade the overall hardware efficiency. Fig.~\ref{fig:feature}(a) illustrates a representative DCIM computation flow (with its first reduction stage replaced by OR gates, as discussed in Section~\ref{sec:3.2}), where partial products are generated from the bitwise multiplication between input bits and weight bits stored in the bit cells. The downstream adder tree reduces the partial products, which are then shifted and accumulated to produce the final outputs and complete the bit-serial multiplication. Lee et al. \cite{Heter} report that the adder tree can account for over 70\% of the total power in DCIMs, indicating that it is a dominant bottleneck. Our own synthesis results in Section~\ref{sec:7.3} also corroborate this trend: excluding the bit cells, the reduction tree accounts for 90\% of the baseline power.

\subsection{OR-Approximated Reduction Tree and Collision Issue} \label{sec:3.2}
To address the high area and power overhead of the DCIM reduction tree, prior works \cite{approx1,approx2} have explored approximate reduction schemes in place of exact addition. Among them, OR-based approximation is particularly attractive because it replaces arithmetic reduction with a simple OR logic. Specifically, the full adders in the first stage of the reduction tree are replaced with OR gates, yielding significant area and power savings. Lee et al. \cite{Heter} report that, among five basic approximations, OR-based addition achieves the largest power and area reductions (87\% and 88\%), making OR-based approximation an appealing strategy for efficient DCIM design. However, it also incurs the largest approximation error and reveals its main limitation: when two partial products have nonzero digits at the same bit position, the OR operation merges them rather than correctly accumulating their values. We refer to this overlap of nonzero digits as a \textit{collision}. Since collisions can occur at any bit position, including the most significant ones, the resulting error can be large.

\subsection{Prior Works on Error Mitigation} \label{sec:3.3}
To alleviate the accuracy degradation induced by approximation errors, several prior works \cite{approx1, approx2, LSAC, BASER, Heter} have proposed higher-level strategies, such as retraining and mapping. Specifically, Lee et al. \cite{Heter} explored four approximation circuits in addition to the OR-based one. In their framework, the optimal combination of circuits is searched for a target neural network model under an accuracy loss constraint, followed by model fine-tuning. However, the resulting circuit is optimized specifically for the target NN model, limiting its applicability to other models. Meanwhile, BASER \cite{BASER} introduced an approximate partial-product compressor combined with a remapping strategy to mitigate approximation errors. While effective, these approaches often require laborious and time-consuming optimization, making them less practical for larger models and datasets. Additionally, the scenarios validated in these works are limited to CNNs evaluated mostly on small-scale datasets such as MNIST, CIFAR-10/100, and Tiny-ImageNet.

While the aforementioned methods address errors at the circuit level, another approach focuses on encoding-based mitigation. Lin et al. \cite{SAE} demonstrated that DCIM can be adapted to support signed-digit-style inputs, showing that encoding-based mitigation is feasible at the hardware level. SAE converts negative numbers with small magnitudes into sign-magnitude format, thereby sparsifying the digits and reducing the likelihood of collisions. Although SAE is validated on large models and complex datasets, its design is tailored to vision transformers. Besides, SAE requires additional in-memory swap (IMS) circuit modification that interchanges the order of weights to achieve the claimed effect. While the applicability of SAE is limited, it demonstrates that signed-digit encoding is a viable strategy for OR-collision mitigation. Whether encoding-based mitigation is competitive against circuit-level approximate-adder approaches \cite{approx1,approx2,LSAC,BASER,Heter} remains a separate question. Among these, the methods in \cite{approx1}, \cite{approx2}, \cite{LSAC}, and \cite{Heter} rely on model-specific retraining or fine-tuning to recover accuracy, while BASER \cite{BASER} instead adopts a retraining-free weight remapping; both categories, however, require optimization tailored to the target model, limiting their generalizability. This work focuses on advancing the encoding-based paradigm itself, and Section~\ref{sec:8} provides an empirical comparison against a representative circuit-level approach to help situate PSD's practical relevance.

\setlength{\tabcolsep}{5pt}
\begin{table}[t!]
    \centering
    \caption{Qualitative Comparison of Error-Mitigation Approaches for Approximate DCIM}
    \begin{tabularx}{\linewidth}{c||c|c|c}
        \thickhline
         & Lee et al. \cite{Heter} & SAE \cite{SAE} & \textbf{Proposed PSD} \\
        \midhline
        \textbf{Training} & \textcolor{red}{Required} & \textcolor{grn}{Free} & \textcolor{grn}{\textbf{Free}} \\
        \hline
        \textbf{Accuracy Loss} & \textcolor{grn}{Low} & \textcolor{orange}{Moderate} & \textcolor{grn}{\textbf{Low (lossy variant)}} \\
        \hline
        \multirow{2}{*}{\textbf{Task Coverage}} & \textcolor{orange}{Classification} & \textcolor{orange}{Classification} & \textcolor{grn}{\textbf{Classification}} \\
         & \textcolor{orange}{Only} & \textcolor{orange}{Only} & \textcolor{grn}{\textbf{+ Lang. Modeling}}  \\
        \hline
        \textbf{Models} & \textcolor{orange}{CNN} & \textcolor{orange}{Transformer} & \textcolor{grn}{\textbf{CNN/Transformer}} \\
        \hline
        \textbf{Model-Specific} & \multirow{2}{*}{\textcolor{red}{Required}} & \multirow{2}{*}{\textcolor{grn}{Free}} & \multirow{2}{*}{\textcolor{grn}{\textbf{Free}}} \\
        \textbf{HW Search} & & & \\
        \thickhline
    \end{tabularx}
    \label{tab:abstract_comparison}
    \vspace{2mm}
\end{table}

\subsection{Signed-Digit Representation and Its Challenges in Error Mitigation} \label{sec:3.4}
Although SAE exploits the redundancy in signed-digit representation to sparsify the digits, aggressive sparsification may not always improve the accuracy and, in some cases, can even degrade it. Let the signed-digit representation be denoted by
\[
S=(s_{n-1}\ s_{n-2}\ \cdots\ s_0)_\mathrm{SD}=\sum_{i=0}^{n-1}s_i\cdot 2^i,\quad s_i\in\{-1, 0, 1\}.
\]
One of the most efficient approaches to sparsifying the digits is \textit{canonical signed-digit (CSD)}, which attains the minimum number of nonzero digits. Consider the input numbers $14$ and $76$. Without any encoding, their sum under OR-based approximation becomes $(0\ 0\ 0\ 0\ 1\ 1\ 1\ 0)_2\mid(0\ 1\ 0\ 0\ 1\ 1\ 0\ 0)_2=78$, which deviates from the correct value $90$ by $12$.

With CSD encoding, the numbers are transformed to $14=(0\ 0\ 0\ 1\ 0\ 0\ \text{-}1\ 0)_\mathrm{SD}$ and $76=(0\ 1\ 0\ 1\ 0\ \text{-}1\ 0\ 0)_\mathrm{SD}$. Despite the increase in the sparsity of both numbers, the encoded sum under OR approximation results in $74$, a deviation of $16$, which is even worse. This occurs because CSD suppresses nonzero bits in lower bit positions by propagating 1-bits to higher bit positions (toward the most significant bit, MSB). When pairwise information is not considered, these generated 1-bits may introduce new collisions at higher bit positions, leading to a larger deviation from the correct result.

This limitation motivates a pairwise signed-digit encoding framework that selects the two representations jointly for collision mitigation. For example, a better representation pair for the aforementioned numbers would be $14=(0\ 0\ 0\ 1\ 0\ 0\ \text{-}1\ 0)_\mathrm{SD}, 76=(0\ 1\ 0\ 0\ 1\ 1\ 0\ 0)_\mathrm{SD}$, where the collision is completely avoided.

Overall, as shown in Table~\ref{tab:abstract_comparison}, this work introduces an encoding-based error mitigation approach for OR-approximated DCIM that addresses the limitations of prior work. The proposed PSD method provides a training-free solution to reduce accuracy loss, applicable to both CNN and Transformer models, while requiring no model-specific hardware customization.

\section{Pairwise Signed-Digit Conversion and Theoretical Foundations} \label{sec:4}
In this section, we derive the essential theoretical foundations of the pairwise signed-digit conversion, including the optimality property and the minimum-collision guarantee. These results serve as the algorithmic core of the proposed encoding framework in Section~\ref{sec:5}.

\subsection{Optimality Property of Pairwise Signed-Digit Conversion} \label{sec:4.1}
Before proceeding to the derivation, we introduce several definitions and terms used in this section. Let the $0$-th bit refer to the least significant bit (LSB) of an integer, and the $0$-th digit refer to the rightmost digit. To avoid ambiguity, for a $q$-bit nonzero integer represented in two's complement form, its number of trailing zeros is defined as the maximum number of consecutive zeros starting from the least significant bit. This quantity is denoted by $t(\cdot)$ with the convention $t(0)=q$ and is shown to be invariant across the two's complement representation and all possible signed-digit representations in Appendix~\ref{apd:lemma1}.

To characterize the behavior of pairwise signed-digit conversion, we first establish the following lemma.
\begin{lemma}[Necessity of Collision]
\label{lemma:1}
If two nonzero integers $x$ and $y$ both have $m$ trailing zeros, then a collision at the $m$-th digit is unavoidable in any pair of signed-digit representations.
\end{lemma}
The detailed derivation is provided in Appendix~\ref{apd:lemma1}. We can then establish the optimality property.
\begin{thm}[Optimality Property]
\label{thm:1}
    Given two nonzero $n$-bit signed integers $x$ and $y$, a collision-free pair of length-$n$ signed-digit representations exists if and only if they have different numbers of trailing zeros.
\end{thm}
\begin{proof}
    ($\Rightarrow$) The necessity directly follows from Lemma~\ref{lemma:1}: if two nonzero integers have the same number of trailing zeros, a collision is unavoidable, which contradicts collision-freeness.\\
    ($\Leftarrow$) For sufficiency, consider first the case where $x$ or $y$ equals $-2^{n-1}$. If $t(x)\ne t(y)$, the length-$n$ representation $-2^{n-1}=(-1\ 0\ \cdots\ 0)_\mathrm{SD}$ is already collision-free with the sign-magnitude representations of other numbers. We therefore focus on $x,y\in[-2^{n-1}+1,2^{n-1}-1]$. In addition, since collisions depend only on whether the digits are nonzero, not on their signs, it suffices to consider $x,y>0$ and $t(x)<t(y)$.

    The proof is constructive and proceeds by mathematical induction on $n$. Since we consider positive $x$ and $y$, the most significant bits (MSBs) are zero. We then complete the proof by first considering the lower $n-2$ bits and then incorporating the $(n-2)$-th bit. For the lower $n-2$ bits, we first prepend a leading zero to form a reduced $(n-1)$-bit subproblem. By the inductive hypothesis, the subproblem yields a collision-free pair of length-$(n-1)$ signed-digit representations. Incorporating the $(n-2)$-th bits into this pair results in two cases. In the non-conflicting case, the new digits can be assigned directly without inducing collisions. The non-trivial case occurs when the newly formed digits temporarily create a collision. This case can be resolved by propagating the update through the contiguous zeros until the first nonzero digit to its right. More concretely, the update replaces the contiguous zeros and the first nonzero digit with digits of opposite sign, while adjusting the leading digits accordingly to preserve the represented value. Two examples are given below:
    \begin{align*}
        (0\ \ \textcolor{red}{1}\ \ 0\ \cdots\ 0\ \ 1)_\mathrm{SD}&\Rightarrow(1\ \ \textcolor{grn}{0}\ \text{-}1\ \cdots\ \text{-}1\ \text{-}1)_\mathrm{SD},\\
        (0\ \ \textcolor{red}{1}\ \ 0\ \cdots\ 0\ \text{-}1)_\mathrm{SD}&\Rightarrow(0\ \ \textcolor{grn}{0}\ \ 1\ \cdots\ \ 1\ \ 1)_\mathrm{SD}.
    \end{align*}
    This construction changes only the digits from the temporary collision digit down to the first nonzero digit below it, thereby leading to a collision-free pair.

    Hence, for two integers $x$ and $y$ with $t(x)\ne t(y)$, a collision-free pair of length-$n$ signed-digit representations can be constructed. The detailed inductive construction is provided in Appendix~\ref{apd:thm1}.
\end{proof}

We refer to the above transformation as the collision-resolution update (\texttt{Resolve} in Algorithm~\ref{alg:lossless_psd}). This update is the core component of the proposed encoding framework and will be employed in Section~\ref{sec:5.1}. It eliminates the temporary collision that arises from the recursive construction, and importantly, affects only the digits from the collided digit down to the first nonzero digit to its right, together with the digit above it.
    
\subsection{Minimum-Collision Guarantee of Pairwise Signed-Digit Conversion}
In the previous subsection, we proved that a collision-free signed-digit pair always exists for two integers with different numbers of trailing zeros. We now establish the minimum-collision guarantee for integer pairs with the same number of trailing zeros.

For two integers with the same number of trailing zeros, the following guarantee holds for signed-digit conversion.
\begin{thm}[Minimum-Collision Guarantee]
\label{thm:2}
    Given two nonzero $n$-bit signed integers $x$ and $y$, if they both have $m$ trailing zeros, then there exists a pair of length-$n$ signed-digit representations in which only the $m$-th digits collide.
\end{thm}
\begin{proof}
    First, we construct a new integer
    \[
    x'=x-\mathrm{sgn}(x)\cdot2^m.
    \]
    Note that $|x'|=|x|-2^m<2^{n-1}$, and $x'$ has at least $m+1$ trailing zeros, whereas $y$ has $m$ trailing zeros. If $x'=0$, the all-zero representation trivially forms a collision-free pair with any representation of $y$; otherwise, Theorem~\ref{thm:1} applies. Therefore, there exists a length-$n$ collision-free pair $(x'_\text{SD}, y_\text{SD})$.
    
    Since $x'$ has at least $m+1$ trailing zeros, the $m$-th digit of $x'_\mathrm{SD}$ is zero (Appendix~\ref{apd:lemma1}), and we can construct a signed-digit representation of $x$ by changing the $m$-th digit of $x'_\text{SD}$ from $0$ to $\mathrm{sgn}(x)$. The resulting representation collides with $y_\text{SD}$ only at the $m$-th digit. This completes the proof.
\end{proof}
In this section, we established two structural results for pairwise signed-digit conversion. Theorem~\ref{thm:1} characterizes when a collision-free signed-digit pair exists, whereas Theorem~\ref{thm:2} shows that otherwise the collision can be confined to the first unavoidable digit. Together with the collision-resolution update introduced above, these results form the basis of the lossless PSD encoding scheme presented in the next section.
\section{PSD: Pairwise Signed-Digit Encoding} \label{sec:5}
Building on the structural results in Section~\ref{sec:4}, we now develop PSD as a practical pairwise encoding framework for OR-approximated DCIM. The design objective is to convert each neighboring operand pair into signed-digit representations with minimal collisions before OR-based reduction. Two types of encoding schemes are proposed. Lossless PSD preserves exact representability, whereas lossy PSD removes the remaining unavoidable collision through controlled encoding loss.

\subsection{Lossless PSD} \label{sec:5.1}
Theorems~\ref{thm:1} and \ref{thm:2} imply that any two integers admit a pair of signed-digit representations with at most one collision. Moreover, their proofs naturally lead to a recursive construction. Motivated by this construction, we propose lossless PSD. The key design concept is to transform an unavoidable-collision case into an avoidable one by first moving the digit where the unavoidable collision occurs to a higher position. The resulting pair is then encoded recursively, and the moved digit is finally compensated at its original position to preserve exact representability. Algorithm~\ref{alg:lossless_psd} illustrates this recursive implementation, which converts two $n$-bit signed integers $x$ and $y$ into length-$n$ collision-minimized signed-digit representations $x_e$ and $y_e$.

\SetArgSty{textup}
\SetKwProg{Fn}{Procedure}{:}{}
\SetKwFunction{FEnc}{Encode}
\SetKwFunction{FRes}{Resolve}
\begin{algorithm}[t!]
    \caption{Lossless PSD Encoding}
    \label{alg:lossless_psd}
    \small
    \KwIn{$n$-bit two's complement integers $x,y$}
    \KwOut{Length-$n$ signed-digit representations $x_e,y_e$}
    $x_e,y_e\gets$\FEnc{$|x|,\ |y|,\ n$}\;
    Apply the signs of $x$ and $y$ to $x_e$ and $y_e$, respectively\;
    \BlankLine
    \Fn{\FEnc{$a,b,n$}}{
        $x_e,y_e\gets[0,\cdots,0]$ (length $n$);\ $\gamma\gets 0$\;
        \If{$ab\ne0$ and $t(a)=t(b)$}{
            $t\gets t(a)$;\ $\gamma\gets$\leIf{$a<2^{n-1}$}{$-1$}{$1$}
            $a\gets a-\gamma\cdot2^t$\;
        }
        \uIf{$n=1$}{
            $x_e[0]\gets a$;\ $y_e[0]\gets b$\;
        }\Else{
            $h\gets 2^{n-2}$\;
            $x_e[0{:}n{-}2],\,y_e[0{:}n{-}2]\gets\textsc{Encode}(a\bmod h,\ b\bmod h,\ n-1)$\;
            $\alpha\gets\lfloor a/h\rfloor+x_e[n-2]$\;
            $\beta \gets\lfloor b/h\rfloor+y_e[n-2]$ \tcp*{$\alpha,\beta\in\{0,1,2\}$}
            \uIf{$\alpha=1$ and $\beta=1$}{
                $k_x,k_y\gets$ position of the highest nonzero digits of $x_e,y_e$ below position $n-2$ ($-1$ if none)\;
                \uIf{$k_x>k_y$}{
                    $x_e,y_e\gets$\FRes{$x_e,y_e,k_x,n$}\;
                }\Else{
                    $y_e,x_e\gets$\FRes{$y_e,x_e,k_y,n$}\;
                }
            }\Else{
                $x_e[n-1]\gets\lfloor\alpha/2\rfloor$;\ $x_e[n-2]\gets\alpha\bmod 2$\;
                $y_e[n-1]\gets\lfloor\beta/2\rfloor$;\ $y_e[n-2]\gets\beta\bmod 2$\;
            }
        }
        \lIf{$\gamma\ne0$}{$x_e[t]\gets\gamma$}
        \Return{$x_e,y_e$}
    }
    \BlankLine
    \Fn{\FRes{$u,v,k,n$}}{
        $s\gets u[k]$\;
        $u[n{-}1{:}k]\gets\big(\tfrac{1+s}{2},\,0,\,-s,\cdots,-s\big)$\;
        $v[n{-}1{:}n{-}2]\gets(0,1)$\;
        \Return{$u,v$}\;
    }
\end{algorithm}

Algorithm~\ref{alg:lossless_psd} takes magnitudes before encoding. The magnitude of an $n$-bit two's complement integer lies in $[0,2^{n-1}]$, where $2^{n-1}$ exceeds the two's complement range but is representable with $n$ signed digits, so \texttt{Encode} operates on $[0, 2^{n-1}]$ and requires no special case. Each step splits off the top two digits, giving $\alpha,\beta\in\{0,1,2\}$. The only conflicting case is $\alpha=\beta=1$, where both operands would place a $1$ at digit $n-2$; it is handled by the collision-resolution update \texttt{Resolve}. Let $z$ be the operand whose highest nonzero digit below $n-2$ is higher, at position $k$ with value $s\in\{\pm1\}$; the two positions differ because the subproblem is collision-free. Digits $n-2$ to $k$ of $z$ represent $2^{n-2}+s2^k=\frac{1+s}{2}2^{n-1}-s\sum_{i=k}^{n-3}2^i$, and are rewritten accordingly. The other operand keeps its $1$ at digit $n-2$, and since all of its nonzero digits below $n-2$ lie below $k$, the pair becomes collision-free. Unlike the proof of Theorem~\ref{thm:2}, \texttt{Encode} adds $2^t$ to $a$ and compensates with a $-1$ digit at position $t$. When $a=2^{n-1}$, it instead subtracts $2^t$ and compensates with a $+1$ digit to maintain representability; the argument is unchanged, since $a+2^t\le 2^{n-1}$ also has at least $t+1$ trailing zeros.

The behavior of lossless PSD follows directly from Theorems~\ref{thm:1} and \ref{thm:2} and guarantees collision-minimized outputs. Specifically, if the inputs have different numbers of trailing zeros, the resulting pair of signed-digit representations is collision-free. Otherwise, the pair contains only one collision at the first unavoidable digit. Since lossless PSD does not fully eliminate collisions, unavoidable collisions may still occur at higher-order digits, leading to non-negligible computational errors. This limitation motivates the development of a fully collision-free encoding scheme.

\subsection{Lossy PSD} \label{sec:5.2}
While lossless PSD achieves collision-free encoding in many cases, Lemma~\ref{lemma:1} shows that an unavoidable collision remains when the two inputs have the same number of trailing zeros. To address this limitation, we present lossy PSD, which intentionally introduces a controllable encoding loss to eliminate all collisions. The key idea of lossy PSD is to slightly modify one input so that the resulting pair has different numbers of trailing zeros, thereby enabling collision-free signed-digit encoding.

Algorithm~\ref{alg:lossy_psd} implements the lossy PSD encoding scheme. Unlike lossless PSD, lossy PSD first examines the number of trailing zeros of $x$ and $y$. If $t(x)=t(y)$ and both inputs are nonzero, $x$ is modified to make the encoded inputs have different numbers of trailing zeros. In general, $x/|x|$ is added to $x$ to adjust $t(x)$. To ensure representability within length-$n$ signed-digit form, the corner case $x=-2^{n-1}$ is handled separately. After the adjustment, the number pair is converted into a pair of collision-free signed-digit representations by lossless PSD. Note that subtracting $\frac{x}{|x|}$ from $x$ can simplify the modification and eliminate the corner case. However, the current design is more suitable for hardware implementation, as discussed in Section~\ref{sec:7}.

Lossy PSD improves the worst-case error of lossless PSD, specifically the error caused by an unavoidable collision at a higher-order digit, by sacrificing losslessness. A controllable encoding loss is introduced for input pairs beforehand to guarantee a collision-free encoded pair. As a result, the encoding-induced perturbation is limited to one least significant bit of a single input operand.

\SetArgSty{textup}
\begin{algorithm}[t!]
    \caption{Lossy PSD Encoding}
    \label{alg:lossy_psd}
    \small
    \KwIn{$n$-bit two's complement integers $x,y$}
    \KwOut{Length-$n$ signed-digit representations $x_e,y_e$}
    $a\gets|x|$;\ $b\gets|y|$\;
    \If{$ab\ne0$ and $t(a)=t(b)$}{
        \leIf{$a<2^{n-1}$}{$a\gets a+1$}{$a\gets a-1$}
    }
    $x_e,y_e\gets$\FEnc{$a,b,n$}\;
    Apply the signs of $x$ and $y$ to $x_e$ and $y_e$, respectively\;
    

\end{algorithm}

\subsection{Necessity of Pairwise Consideration}
\setlength{\tabcolsep}{0.3mm}
\begin{table}[t]
    \centering
    \vspace{-4mm}
    \caption{Collision Analysis across Different Methods}
    \vspace{-2mm}
    \begin{threeparttable}
        \begin{tabularx}{\linewidth}{c||Y|Y|Y}
            \thickhline
            \multirow{2}{*}{\textbf{Method}} & \multirow{2}{*}{\textbf{Digit Sparsity}} & \textbf{Mean} & \textbf{Bit-Weighted} \\
             & & \textbf{Collided Bits} & \textbf{Severity} \\
            \midhline
            \textbf{Two's Complement} & 50.00\% & 2.00 & 63.75 \\
            \hline
            \textbf{Sign-Magnitude} & 56.20\% & 1.75 & 31.75 \\
            \hline
            \textbf{CSD} & 65.28\% & 1.00 & 28.39 \\
            \hline
            \textbf{SAE \cite{SAE}} & 57.57\% & 1.04 & 16.39 \\
            \hline
            \textbf{Lossless PSD} & 59.70\% & 0.33 & 0.50 \\
            \hline
            \textbf{Lossy PSD*} & 61.09\% & 0.00 & 0.00 \\
            \thickhline
        \end{tabularx}
        \begin{tablenotes}
            \footnotesize
            \item *Lossy PSD eliminates all digit collisions at the cost of a one-LSB input perturbation, which is not included in the reported collision severity.
        \end{tablenotes}
    \end{threeparttable}
    \label{tab:collision_analysis}
\end{table}

To verify the effect of pairwise encoding, we compare PSD with two's complement, sign-magnitude, CSD, and SAE \cite{SAE} in digit sparsity, mean collided bits, and mean bit-weighted severity under an 8-bit uniform distribution. Bit-weighted severity aggregates each collided bit weighted by its positional weight $2^p$, making it jointly governed by two factors: how often collisions occur and where they occur. Table~\ref{tab:collision_analysis} shows that sign-magnitude nearly halves the severity by eliminating sign-bit collisions without largely reducing their frequency, while CSD reduces collision frequency through independent digit-sparsification without substantially lowering the severity contributed by each collision (severity over collided bits). It also echoes our observation in Section~\ref{sec:3.4} that independently minimized representations offer no guarantee of how two operands' nonzero digits align. SAE \cite{SAE} reduces both factors simultaneously, but requires additional in-memory swapping circuitry. In contrast, lossless and lossy PSD substantially reduce collision frequency and severity, or eliminate collision entirely, without requiring additional in-memory modification circuitry.

\section{Analytical Error Estimation and Validation} \label{sec:6}
In this section, we analyze the approximation error in the OR-approximated DCIM. We first define probabilistic models for the weight and activation vectors. We then characterize the single-collision error and derive the corresponding bounds and expected values for the OR-approximated DCIM, both with and without the PSD encoding. Finally, we present an empirical validation of the analysis. Note that the error estimations derived in this section are specific to certain assumed distributions, while the behavior under real distributions is instead evaluated in Section~\ref{sec:8.1}.

\subsection{Probabilistic Model for Error Analysis} \label{sec:6.1}
To analyze the approximation error, we consider a practically motivated probabilistic model for the quantized weights and activations. Specifically, for a $q_w$-bit signed weight vector $\mathbf{W}$ and $q_a$-bit signed activation vector $\mathbf{A}$, we assume that their components are independently and identically distributed according to $P_w^{q_w}$ and $P_a^{q_a}$, respectively, and that $\mathbf{W}$ and $\mathbf{A}$ are mutually independent. In addition, we assume that $P_w^{q_w}$ is symmetric about $-0.5$, which holds exactly for a uniform distribution over the full $q_w$-bit range and approximately for wide zero-mean distributions.

We first define the probability mass function for the number of trailing zeros. For $X\sim P^q$, let $P_0^q(t)$ denote the probability that $X$ has $t$ trailing zeros. Then,
\begin{equation}
P_0^{q}(t)=\begin{cases}
    \sum_{k=-2^{q-t-2}}^{2^{q-t-2}-1}P^q((2k+1)\cdot2^t),\quad\text{if }t< q-1,\\
    P^q(-2^{q-1}),\hfill\text{if }t=q-1,\\
    P^q(0),\hfill\text{if }t=q,\\
    0,\hfill\text{otherwise}.
\end{cases}
\end{equation}
For later use, we further decompose $P_0^q(t)$ into the contributions from negative and nonnegative integers:
\begin{equation}
    P_0^q(t)=P_0^{q,-}(t)+P_0^{q,+}(t).
\end{equation}
$P_0^{q,-}(t)$ and $P_0^{q,+}(t)$ denote the contributions from $X<0$ and $X\ge0$, respectively. In particular, for the marginal case $t=q-1$, only negative integers contribute, i.e., $P_0^q(q-1)=P_0^{q,-}(q-1)$.

We then define the bit marginals of $P^q$. Let $P^{q,b}(0)$ and $P^{q,b}(1)$ denote the probabilities that the $b$-th bit of $X\sim P^q$ is $0$ and $1$, respectively. Then,
\begin{equation}
P^{q,b}(0)=\begin{cases}
    \sum_{k=-2^{q-b-2}}^{2^{q-b-2}-1}P^q(2k\cdot2^b\le X<(2k+1)\cdot2^b),\\
    \hfill b\ne q-1,\\
    P^q(X\ge0),\hfill b=q-1,
\end{cases}\\
\end{equation}
and
\begin{equation}
P^{q,b}(1)=1-P^{q,b}(0).
\end{equation}
When $P^q$ is instantiated as the weight or activation distribution, the corresponding bit marginals are denoted by $P_w^{q_w,b}$ and $P_a^{q_a,b}$, respectively. Moreover, by the assumed symmetry of $P_w^{q_w}$ about $-0.5$, we have $P_w^{q_w,b}(0)=P_w^{q_w,b}(1)=0.5$.

The quantities $P_0^q(t)$ and $P^{q,b}(\cdot)$ will serve as the basic ingredients for the collision probability and error analysis in the following subsections.

\subsection{Collision Probability of Activation under Two's Complement, Lossless PSD, and Lossy PSD} \label{sec:6.2}
We begin by analyzing a single first-stage full adder, i.e., a pair of neighboring operands in the OR-approximated adder tree; the analysis extends to a full DCIM column by accounting for the number of first-stage full adders. The approximated operation is given by
\begin{gather*}
O^{(i)}_{b_a}=(\mathcal{P}^{(2i)}_{b_a}\ |\ \mathcal{P}^{(2i+1)}_{b_a}) + \Delta^{(i)}_{b_a},\\
\mathcal{P}^{(j)}_{b_a}=\begin{cases}
    W_{j},\quad\text{if }A_{j}[b_a]> 0,\\
    \overline{W_{j}},\quad\text{if }A_{j}[b_a]< 0,\\
    0,\qquad\text{otherwise,}
\end{cases}\\
\Delta^{(i)}_{b_a}=\mathbbm{1}(A_{2i}[b_a]<0)+\mathbbm{1}(A_{2i+1}[b_a]<0).
\end{gather*}
Here, $O^{(i)}_{b_a}$ denotes the output of the $i$-th approximated adder for the $b_a$-th activation digits $A_{2i}[b_a]$ and $A_{2i+1}[b_a]$, with compensation term $\Delta^{(i)}_{b_a}$. Under two's complement representation, $A_j[q_a-1]\in\{0,-1\}$, whereas the other digits take values in $\{0,1\}$. Since approximation error occurs only when both the activation digits are nonzero and the corresponding partial-product bits collide, we first characterize the collision behavior of the activation digits.

Let $\mathcal{C}_{b_a}$ denote the collision event at the $b_a$-th position. Under two's complement representation, this event occurs when both operands have nonzero digits at position $b_a$. Hence,
\begin{equation}
P_\mathrm{TC}(\mathcal{C}_{b_a})=[P_a^{q_a,b_a}(1)]^2.
\end{equation}

For lossless PSD, Theorems~\ref{thm:1} and \ref{thm:2} imply that a collision at position $b_a$ occurs only when both activations have exactly $b_a$ trailing zeros. Therefore,
\begin{equation}
P_\mathrm{PSD}(\mathcal{C}_{b_a})=[P_0^{q_a}(b_a)]^2.
\end{equation}

For lossy PSD, collisions are eliminated by modifying one of the activations whenever the lossless construction would leave an unavoidable collision. The modification events can be partitioned into three cases according to the value of $A_{2i}$: (i) $A_{2i}>0$, (ii) $-2^{q_a-1}<A_{2i}<0$, and (iii) $A_{2i}=-2^{q_a-1}$. In cases (i) and (iii), lossy PSD adds $1$ to $A_{2i}$, whereas in case (ii), it adds $-1$ to $A_{2i}$. The probability of these three cases is given by
\begin{align}
    P_\mathrm{PSD}(A_{2i}>0,\mathcal{C})&=\sum_{b_a=0}^{q_a-2}P_0^{q_a}(b_a)P_0^{q_a,+}(b_a),\\
    P_\mathrm{PSD}(-2^{q_a-1}<A_{2i}<0,\mathcal{C})&=\sum_{b_a=0}^{q_a-2}P_0^{q_a}(b_a)P_0^{q_a,-}(b_a),\\
    P_\mathrm{PSD}(A_{2i}=-2^{q_a-1},\mathcal{C})&=P_a^{q_a}(-2^{q_a-1})P_0^{q_a}(q_a-1)\nonumber\\
    &=[P_0^{q_a}(q_a-1)]^2.
\end{align}
Here, $P_\mathrm{PSD}(\cdot,\mathcal{C})$ denotes the joint probability with the union event of collisions over all positions, i.e., $\mathcal{C}=\bigcup_{b_a=0}^{q_a-1}\mathcal{C}_{b_a}$.

\subsection{Single-Collision Error Magnitude} \label{sec:6.3}
We next characterize the error induced by a single activation collision. When the activation digits $A_{2i}[b_a]$ and $A_{2i+1}[b_a]$ collide, the resulting error at the $i$-th full adder, $\mathcal{E}_{b_a}^{(i)}$, can be decomposed across partial-product-bit position, $b_p$, as
\begin{align}
    \mathcal{E}^{(i)}_{b_a}=\sum_{b_p=0}^{q_w-1}s_{b_p}^{q_w}2^{b_p}\mathcal{E}_{b_a,b_p}^{(i)},
    \label{eq:single_collision_error}
\end{align}
where $s_b^q=\mathbbm{1}\{b\ne q-1\}-\mathbbm{1}\{b=q-1\}$ accounts for the sign of the $b$-th weight bit under two's complement representation, and $\mathcal{E}_{b_a,b_p}^{(i)}$ is the corresponding bit-level error indicator.

Under the collision event $\mathcal{C}_{b_a}$, the conditional expectation of each bit-level indicator is $\mathbbm{E}[\mathcal{E}_{b_a,b_p}^{(i)}\mid \mathcal{C}_{b_a}]=0.25$ (derivation in Appendix~\ref{apd:error}), which yields the conditional expectation of the single-collision error $\mathbbm{E}[\mathcal{E}_{b_a}^{(i)}\mid\mathcal{C}_{b_a}]=-0.25$. Additionally, its error bound is given by
\begin{equation}
-2^{q_w-1}\le \mathcal{E}_{b_a}^{(i)}\le 2^{q_w-1}-1.
\end{equation}

These results are used to derive the worst-case bounds and expected errors in the following subsections.

\subsection{Worst-Case Bounds on Approximation Error} \label{sec:6.4}
Combining the single-collision error analysis in Section~\ref{sec:6.3} across all activation digits, the overall approximation error is
\begin{align}
\label{eq:overall_error}
\mathcal{E}^{(i)}=&\sum_{b_a=0}^{q_a-1}2^{b_a}\mathcal{E}_{b_a}^{(i)}.
\end{align}

For two's complement, bounding each bit-level contribution in \eqref{eq:single_collision_error} relies on a key structural fact: for a fixed partial-product bit $b_p$, the term at the activation's MSB position $\mathcal{E}_{q_a-1,b_p}^{(i)}$ and the terms at the non-MSB activation positions $\mathcal{E}_{b_a\neq q_a-1,b_p}^{(i)}$ cannot be simultaneously nonzero. This is because the collision at the activation's MSB position results from both activation digits being $-1$, whereas the non-MSB collision results from both activation digits being $1$. In other words, the MSB collision uses the complemented weight bit $\overline{W_j}[b_p]$, while the non-MSB collision uses the raw weight bit $W_j[b_p]$. Since the weight bits are fixed, the two collision conditions cannot both hold.

Consequently, the accumulated contribution across all $q_a$ activation digits at a fixed weight bit $b_p$,
\begin{equation}
    \sum_{b_a=0}^{q_a-1}2^{b_a} \mathcal{E}_{b_a,b_p}^{(i)}=2^{q_a-1}\mathcal{E}_{q_a-1,b_p}^{(i)} + \sum_{b_a=0}^{q_a-2} 2^{b_a} \mathcal{E}_{b_a,b_p}^{(i)},
\end{equation}
has at most one of its two terms nonzero, bounding the sum to at most $2^{q_a-1}$. Since the weighted sum across all $q_w$ weight-bit positions, with their respective powers of two and signs, is equivalent to scaling by a $q_w$-bit signed integer whose magnitude is at most $2^{q_w-1}$, the overall error bound is given by

\begin{equation}
    |\mathcal{E}_\mathrm{TC}^{(i)}|\le2^{q_a+q_w-2}.
\end{equation}

Next, for lossless PSD, Theorems~\ref{thm:1} and \ref{thm:2} imply that at most one collision can occur. Equivalently, $\mathcal{E}_{b_a}^{(i)}$ can be nonzero for at most one $b_a$. The overall approximation error can therefore be simplified to
\begin{equation}
\mathcal{E}_\mathrm{LosslessPSD}^{(i)}=2^{b_a}\mathcal{E}_{b_a}^{(i)},\quad0\le b_a<q_a,
\end{equation}
and the corresponding bound is given by
\begin{equation}
|\mathcal{E}_\mathrm{LosslessPSD}^{(i)}|\le 2^{q_a-1}\cdot2^{q_w-1}=2^{q_w+q_a-2}.
\end{equation}
Thus, although lossless PSD restricts the number of collisions to at most one, its worst-case bound remains unchanged because the remaining collision may still occur at the most significant activation digit.

Finally, for lossy PSD, the unavoidable collision is removed by modifying one of the activations by $\pm1$. The resulting error is either $0$ or $\mp W_{2i}$, so
\begin{equation}
|\mathcal{E}_\mathrm{LossyPSD}^{(i)}|\le|W_{2i}|\le2^{q_w-1}.
\end{equation}

Unlike two's complement and lossless PSD, the worst-case bound of lossy PSD is substantially tighter and independent of the activation bitwidth. These results show that reducing collision count alone does not necessarily improve the worst-case bound, whereas eliminating the unavoidable collision leads to a clear worst-case advantage.

\renewcommand{\arraystretch}{1.8}
\begin{table}[t!]
    \caption{Analysis of Approximation Error}
    \centering
    \begin{tabularx}{\linewidth}{c||c|Y}
        \thickhline
         & \textbf{Error Bound} & \textbf{Expected Error} \\
        \midhline
        \textbf{Two's Complement} & $2^{q_w+q_a-2}$ & $-0.25\sum_{b_a=0}^{q_a-1}2^{b_a}[P_a^{q_a,b_a}(1)]^2$ \\
        \hline
        \textbf{Lossless PSD} & $2^{q_w+q_a-2}$ & $-0.25\sum_{b_a=0}^{q_a-1}2^{b_a}[P_0^{q_a}(b_a)]^2$ \\
        \hline
        \multirow{2}{*}{\textbf{Lossy PSD}} & \multirow{2}{*}{$2^{q_w-1}$} & $-0.5\Big[\sum_{b_a=0}^{q_a-1}s^{q_a}_{b_a}P_0^{q_a}(b_a)$ \\
         & & \hfill$[P_0^{q_a,-}(b_a)-P_0^{q_a,+}(b_a)]\Big]$ \\
        \thickhline
    \end{tabularx}
    \label{tab:analytic_result}
    \vspace{2mm}
\end{table}

\subsection{Expected Approximation Error}
We next derive the expected approximation error by combining the collision probabilities in Section~\ref{sec:6.2} with the single-collision result in Section~\ref{sec:6.3}.

For two's complement representation, substituting $P_\mathrm{TC}(\mathcal{C}_{b_a})$ from Section~\ref{sec:6.2} and $\mathbbm{E}[\mathcal{E}_{b_a}^{(i)}\mid \mathcal{C}_{b_a}]=-0.25$ from Section~\ref{sec:6.3} into \eqref{eq:overall_error} gives
\begin{equation}
\mathbbm{E}[\mathcal{E}_\mathrm{TC}^{(i)}]=-0.25\sum_{b_a=0}^{q_a-1}2^{b_a}[P_a^{q_a,b_a}(1)]^2.
\label{eq:tc_error}
\end{equation}
For lossless PSD, the same substitution yields
\begin{equation}
\mathbbm{E}[\mathcal{E}_\mathrm{LosslessPSD}^{(i)}]=-0.25\sum_{b_a=0}^{q_a-1}2^{b_a}[P_0^{q_a}(b_a)]^2.
\label{eq:lossless_error}
\end{equation}


For lossy PSD, incrementing or decrementing one activation by $1$ induces an error of $-W_j$ or $+W_j$, respectively. Following the three modification cases defined in Section~\ref{sec:6.2}, the positive and minimum activation cases contribute $-W_j$, whereas the negative non-minimum case contributes $+W_j$. Since $W$ and $A$ are independent, using $\mathbbm{E}[W_j]=-0.5$, we obtain
\begin{align}
&\mathbbm{E}[\mathcal{E}_\mathrm{LossyPSD}^{(i)}]\nonumber\\
=\ &P_\mathrm{PSD}(A_{2i}>0,\mathcal{C})\cdot\mathbbm{E}[-W_j]\nonumber\\
+ &P_\mathrm{PSD}(-2^{q_a-1}<A_{2i}<0,\mathcal{C})\cdot\mathbbm{E}[W_j]\nonumber\\
+ &P_\mathrm{PSD}(A_{2i}=-2^{q_a-1},\mathcal{C})\cdot\mathbbm{E}[-W_j]\nonumber\\
=&-0.5\Bigg[\sum_{b_a=0}^{q_a-1}s^{q_a}_{b_a}P_0^{q_a}(b_a)[P_0^{q_a,-}(b_a)-P_0^{q_a,+}(b_a)]\Bigg].
\end{align}

The worst-case bounds and expected errors derived above are summarized in Table~\ref{tab:analytic_result}. For a full DCIM column, both the error bound and the expected error scale linearly with the number of first-stage full adders. The next subsection presents an empirical validation of these results.

\renewcommand{\arraystretch}{1.2}
\begin{table}[t]
    \centering
    \caption{Theoretical and Empirical Expected Error across Bitwidths}
    \begin{threeparttable}
        \begin{tabularx}{\linewidth}{c||c|Y|Y}
            \thickhline
            \textbf{\ q\ } & \textbf{\ Two's Complement\ } & \textbf{Lossless PSD} & \textbf{Lossy PSD} \\
            \midhline
            2 & $-0.1875$ & $-0.09375$ & $0.03125$ \\
            \hline
            4 & $-0.9375$ & $-0.1171875$ & $1.953\times10^{-3}$ \\
            \hline
            6 & $-3.9375$ & $-0.123047$ & $1.221\times10^{-4}$ \\
            \hline
            8 & $-15.9375$ & $-0.124512$ & $7.629\times10^{-6}$ \\
            \thickhline
        \end{tabularx}
        \begin{tablenotes}
            \footnotesize
            \item *Theoretical and empirical values are identical to the reported precision
        \end{tablenotes}
    \end{threeparttable}
    \label{tab:empirical_validation}
\end{table}

\subsection{Empirical Validation}
To validate the closed-form expected-error expressions in Table~\ref{tab:analytic_result}, we compare theoretical values against empirical results obtained via exhaustive enumeration under uniform weight and activation distributions, with both operands quantized to bitwidth $q_w=q_a=q\in\{2,4,6,8\}$. Since the enumeration space grows exponentially with $q$, exhaustive validation is performed up to $q=8$, which matches the W8A8 precision used in all subsequent evaluations. As summarized in Table~\ref{tab:empirical_validation}, the empirical expected errors match the theoretical predictions in Table~\ref{tab:analytic_result}.

As predicted, for two's complement, the collision probability does not decay with bit position under a uniform distribution, so the $2^{b_a}$-weighted contribution grows exponentially with $q$. For lossless PSD, the collision probability decays as $4^{-b_a}$, faster than the $2^{b_a}$ weighting grows, so the sum converges. Finally, for lossy PSD, the $\pm W_j$ corrections of positive and negative activations cancel under a symmetric distribution, leaving only the $-2^{q-1}$ case.
\begin{figure*}[t!]
    \centering
    \includegraphics[width=0.95\linewidth]{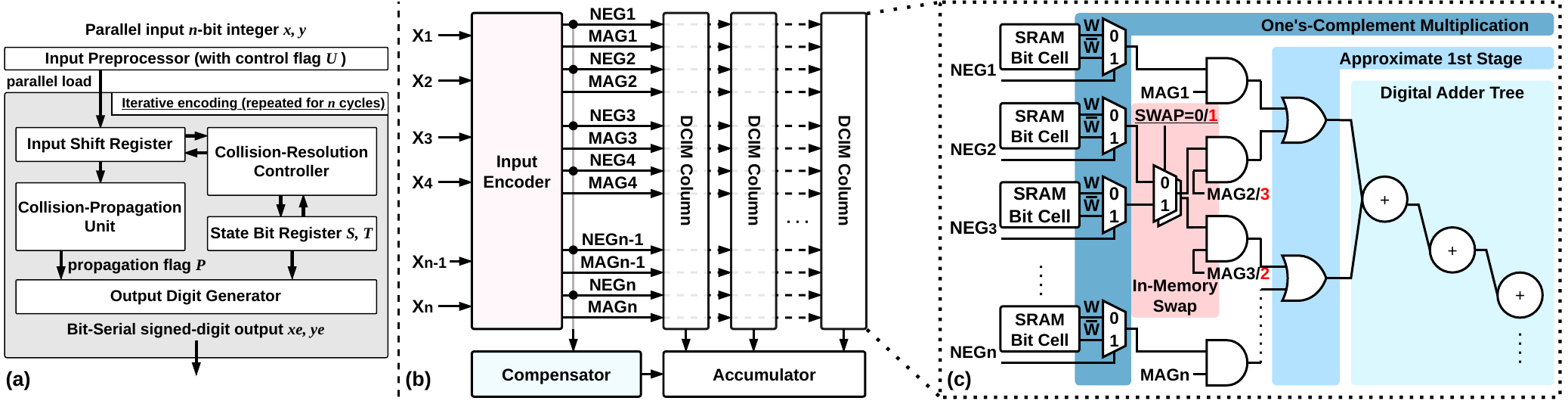}
    \vspace{-4mm}
    \caption{(a) Block diagram of the proposed parallel-load, bit-serial-output encoder; (b) Architecture of the evaluated DCIM processing element (PE) under cell-based flow; (c) Internal structure of the evaluated DCIM columns.}
    \label{fig:hardware_diagram}
    \vspace{-4mm}
\end{figure*}

\section{Hardware Realization and Evaluation} \label{sec:7}
In this section, we present hardware-friendly realizations of the lossless and lossy PSD encoding schemes introduced in Section~\ref{sec:5}. The proposed encoders adopt a parallel-load, bit-serial-output structure: the input pair is loaded in parallel, and one signed-digit pair is generated per cycle. This organization matches the bit-serial computation flow of DCIM and enables streaming operation with low implementation overhead.

\subsection{Hardware Implementation of Lossless PSD}
In Section~\ref{sec:5.1}, lossless PSD is presented in a recursive form. This structure naturally suggests a bit-serial realization, which is well-suited to DCIM. However, \texttt{Resolve} in Algorithm~\ref{alg:lossless_psd} may revise the previously generated digits, so an output digit cannot be finalized immediately when its corresponding bit position is processed. This dependency prevents direct streaming of encoded digits and introduces a substantial pipeline gap between encoding and computation. To improve throughput and enable tighter pipelining with DCIM, we reformulate the encoding algorithm into a hardware-friendly bit-serial form that produces one encoded digit pair per cycle.

Fig.~\ref{fig:hardware_diagram}(a) presents the block diagram of the proposed parallel-load, bit-serial-output encoder, whose algorithmic details are given in Algorithm~\ref{alg:PSD_encoding}. Two properties allow a reformulation that emits digits from the LSB upward. First, the update is local: it rewrites only the digits from the collided digit down to the first nonzero digit below it (Section~\ref{sec:4.1}). Whether digit $i$ is rewritten thus depends only on whether a collision above $i$ is connected to $i$ by a run of zeros, which a look-ahead over the remaining higher bits determines. Second, \texttt{Resolve} rewrites the operand whose nonzero digit below the collision is higher, i.e., the one whose nonzero digit was encountered most recently in LSB-first order, which a single state bit can record. Algorithm~\ref{alg:PSD_encoding} realizes these as the propagation flag $P$ and the state register $S$. Another state register $T$ records whether a nonzero digit has appeared, which identifies the unavoidable collision of Theorem~\ref{thm:2}. Since the magnitude update does not depend on $T$, this collision passes through the same update as an avoidable one, and $T$ only keeps the digit of $x$ from being cleared. The output of Algorithm~\ref{alg:PSD_encoding} is therefore digit-identical to Algorithm~\ref{alg:lossless_psd}.

\SetArgSty{textup}
\begin{algorithm}[t!]
    \caption{Bit-Serial Lossless PSD Encoding}
    \label{alg:PSD_encoding}
    \small
    \KwIn{$n$-bit signed integers $x,y$}
    \KwOut{Encoded signed-digit representations $x_e, y_e$}
    \textbf{Initialize} $x_e,y_e\gets [\ ],\quad S,T\gets 0,0$\;
    \tcp{Input Preprocess}
    \textbf{Set} $U\gets x=-2^{n-1}\text{ and }y=-2^{n-1}$\;
    \textbf{Set} $\text{sign}_x,\text{sign}_y\gets 1\text{ if }x\ge0\text{ else }-1,1\text{ if }y\ge0\text{ else }-1$\;
    \textbf{Set} $x,y\gets |x|,|y|$\;
    \If{$U=1$}{
        $\text{sign}_x\gets1$\;
    }
    \For{$i\gets 1$ \KwTo $n$} {
        $\text{collided}\gets x[0]\mathbin{\&}y[0]$\;
        \tcp{Collision-resolution Update}
        $x^*\gets (x\gg 1) + (\text{collided}\mathbin{\&}\overline{S})$\;
        $y^*\gets (y\gg 1) + (\text{collided}\mathbin{\&}S)$\;
        $S^*\gets \textbf{if }S\textbf{ then }\overline{x[0]}\textbf{ else }y[0]$\;
        $T^*\gets T\mathbin{|}x[0]\mathbin{|}y[0]$\;
        \tcp{Collision Propagation}
        $P\gets \text{0}$\;
        \For{$j\gets n-1$ \KwTo $0$}{
            $P\gets (x^*[j]\mathbin{\&}y^*[j])\mathbin{|}(P\mathbin{\&}\overline{x^*[j]}\mathbin{\&}\overline{y^*[j]})$\;
        }
        \tcp{Output encoded digits}
        \uIf{$\text{collided}$}{
            $x_e\text{.append(}$\\
            $\quad\text{sign}_x\cdot(S\mathbin{|}\overline{T})\cdot(\textbf{if }(P\mathbin{|}\overline{T})\textbf{ then -}1\textbf{ else }1)\text{)}$\;
            $y_e\text{.append(}$\\
            $\quad\text{sign}_y\cdot(\overline{S})\cdot(\textbf{if }P\textbf{ then -}1\textbf{ else }1)\text{)}$\;
        }
        \Else{
            $x_e\text{.append(}$\\
            $\quad\text{sign}_x\cdot(\textbf{if }(S^*\mathbin{|}\overline{P}\mathbin{|}\overline{T^*})\textbf{ then }x[0]\textbf{ else -}1)\text{)}$\;
            $y_e\text{.append(}$\\
            $\quad\text{sign}_y\cdot(\textbf{if }(\overline{S^*}\mathbin{|}\overline{P})\textbf{ then }y[0]\textbf{ else -}1)\text{)}$\;
        }
        $(S,T,x,y)\gets (S^*,T^*,x^*,y^*)$\;
    }
\end{algorithm}

The proposed lossless PSD encoding operates iteratively after the input pair is loaded in parallel. In each cycle, the encoder performs three steps. It first updates the next-cycle magnitudes and state registers based on the current least significant bits. It then computes the propagation flag $P$ to determine whether the collision-resolution effect reaches the current position. Finally, it generates one encoded digit pair and advances to the next cycle. Apart from the input shift registers, the iterative core only requires two state bits, $S$ and $T$, to support bit-serial output, enabling tighter pipelining with the DCIM computation flow.

\subsection{Hardware Implementation of Lossy PSD}
The hardware realization of lossy PSD follows the same parallel-load, bit-serial-output structure as the lossless PSD encoder. The input pair is first loaded into the shift registers, and the encoder generates one signed-digit pair per cycle. The collision-propagation unit, collision-resolution controller, and output digit generator are retained to provide the same streaming interface with the DCIM computation flow.

The main difference lies in the treatment of unavoidable collisions. Lossless PSD needs $T$ to distinguish unavoidable collisions from avoidable ones so that the former are retained. Fixing $T$ and $T^*$ to $1$ instead routes every unavoidable collision through the collision-resolution path, and the resulting digits realize exactly the modification of Algorithm~\ref{alg:lossy_psd}; no separate adder is required.

The number of required state bits is reduced from two to one, and the resulting lossy PSD encoder therefore preserves the same bit-serial streaming behavior as the lossless design while simplifying the control logic.

\begin{figure*}
    \centering
    \includegraphics[width=0.95\linewidth]{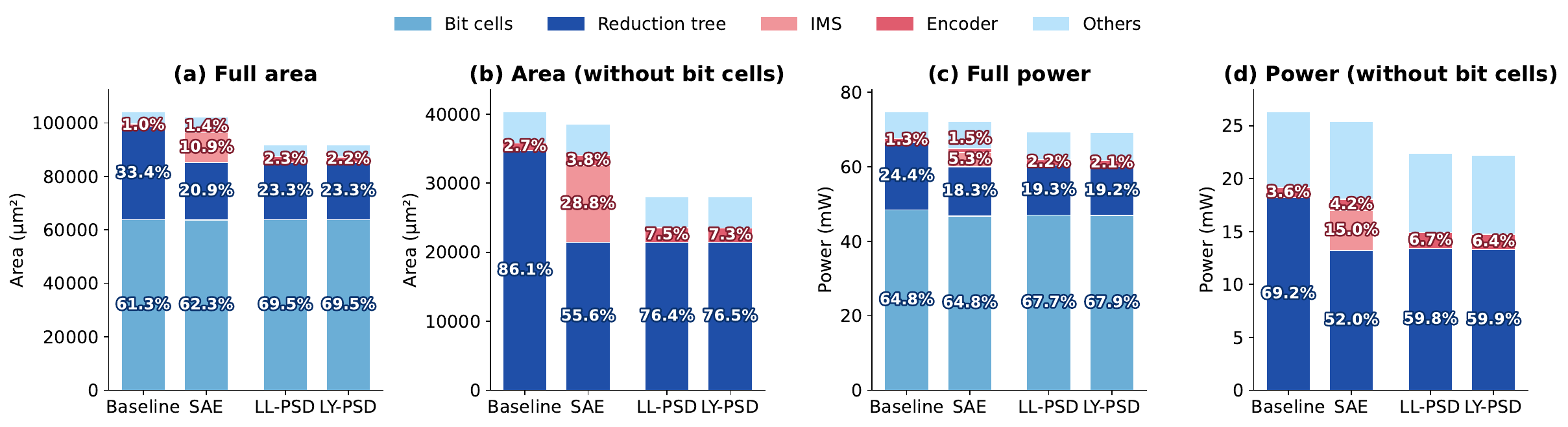}
    \vspace{-4mm}
    \caption{Area and power breakdown of the proposed lossless PSD (LL-PSD) and lossy PSD (LY-PSD) and the compared baseline and prior work (SAE \cite{SAE}). The ratio of each component to the corresponding total is labeled on the graph.}
    \label{fig:hardware_breakdown}
    \vspace{-6mm}
\end{figure*}

\subsection{Hardware Evaluation} \label{sec:7.3}
\subsubsection{Experimental Methodology}
Attributing hardware cost differences to the encoding scheme requires holding all other implementation factors fixed. However, in a full-custom DCIM macro, circuit-level and layout choices are tightly coupled to the macro design and would confound this comparison. We therefore synthesize all designs using Synopsys Design Compiler and a standard cell-based flow with the TSMC 16 nm process, including the SRAM bit cells emulated by flip-flops. The synthesis and power measurement are targeted in the TT corner with standard VT cells, and the cycle time is fixed at 2 ns, achievable by reported 16 nm SRAM DCIM macros \cite{dcim7}. Power is evaluated by PrimeTime PX with zero-delay gate-level simulation, so that the switching activity reflects the encoding alone; glitches, which depend on the physical implementation, are excluded.

\subsubsection{Experimental Setup}
We evaluate the proposed encoders with the PE architecture depicted in Fig.~\ref{fig:hardware_diagram}(b) and (c). The PE is implemented to process W8A8 computation, and the array dimension is set to 64$\times$64. In the evaluated PE, the input activation is processed by an input encoder to generate signed-digit signals (NEG/MAG). The signals are then passed into DCIM columns, where they are multiplied by the weights $W$ stored in SRAM bit cells with one's complement arithmetic. The generated partial products are then aggregated with the OR-approximated reduction tree. Finally, the results are produced by accumulation across bits and compensation to convert one's complement values back to two's complement representation.


We compare our proposed encoders with two additional methods: two's complement input with exact reduction trees as a baseline and SAE \cite{SAE} as a representative prior work. For the baseline PE, the input encoder acts as an input buffer, which converts the parallel-input activations into sequential-output signed-digit signals. For SAE, we implement the encoder and the in-memory swap design as described. The proposed PSD encoders do not rely on the in-memory swap mechanism to recover accuracy. The related circuitry shown in Fig.~\ref{fig:hardware_diagram}(c) is therefore exclusive to SAE and is removed for PSD and the baseline. Apart from the encoders and the SAE-specific in-memory swapping circuitry, all PEs share the same synthesized blocks and timing constraints. All designs use the same pipeline organization, resulting in identical latency and throughput. The power measurement excludes weight loading and uses 64 input activations sampled from a uniform distribution.

\subsubsection{Experimental Results}
Fig.~\ref{fig:hardware_breakdown} shows the area and power breakdown of the synthesized designs, and several observations can be drawn: (i) Both SAE \cite{SAE} and the proposed PSD encoders adopt an OR-approximated reduction tree to mitigate the power and area overhead, yielding reductions of up to 38.3\% in area and 27.5\% in power in the reduction tree relative to the baseline. (ii) Although the area of the proposed PSD encoders is 1.39--1.44$\times$ and 1.90--1.96$\times$ that of SAE and the baseline, respectively, this overhead remains small relative to the area of the bit cells and reduction tree. (iii) The in-memory swap circuitry, required by SAE to maintain the claimed accuracy, incurs a significant area and power overhead, largely offsetting the benefit of the OR-approximated reduction tree. Without the need for the in-memory swap mechanism, the proposed PSD encoders achieve substantially lower area and power than the baseline and SAE.

To verify that these savings carry over to realistic operands, we further evaluate the PEs with int8 activation and weight tiles extracted from six layers each of ResNet-50, DeiT-B, and Llama-3.2-1B, weighted by their MAC counts. The proposed PSD encoders reduce the PE power by 3.5--3.9\%, 10.1--10.5\%, and 9.9--10.4\% respectively (9.0--10.0\%, 25.9--26.6\%, and 23.8--24.5\% excluding bit cells), compared with 2.0\%, 9.3\%, and 7.9\% for SAE. The smaller gain on ResNet-50 stems from its sparse post-ReLU activations, which already keep the switching activity of the baseline reduction tree low.

\begin{figure}[t]
    \centering
    \includegraphics[width=0.95\linewidth]{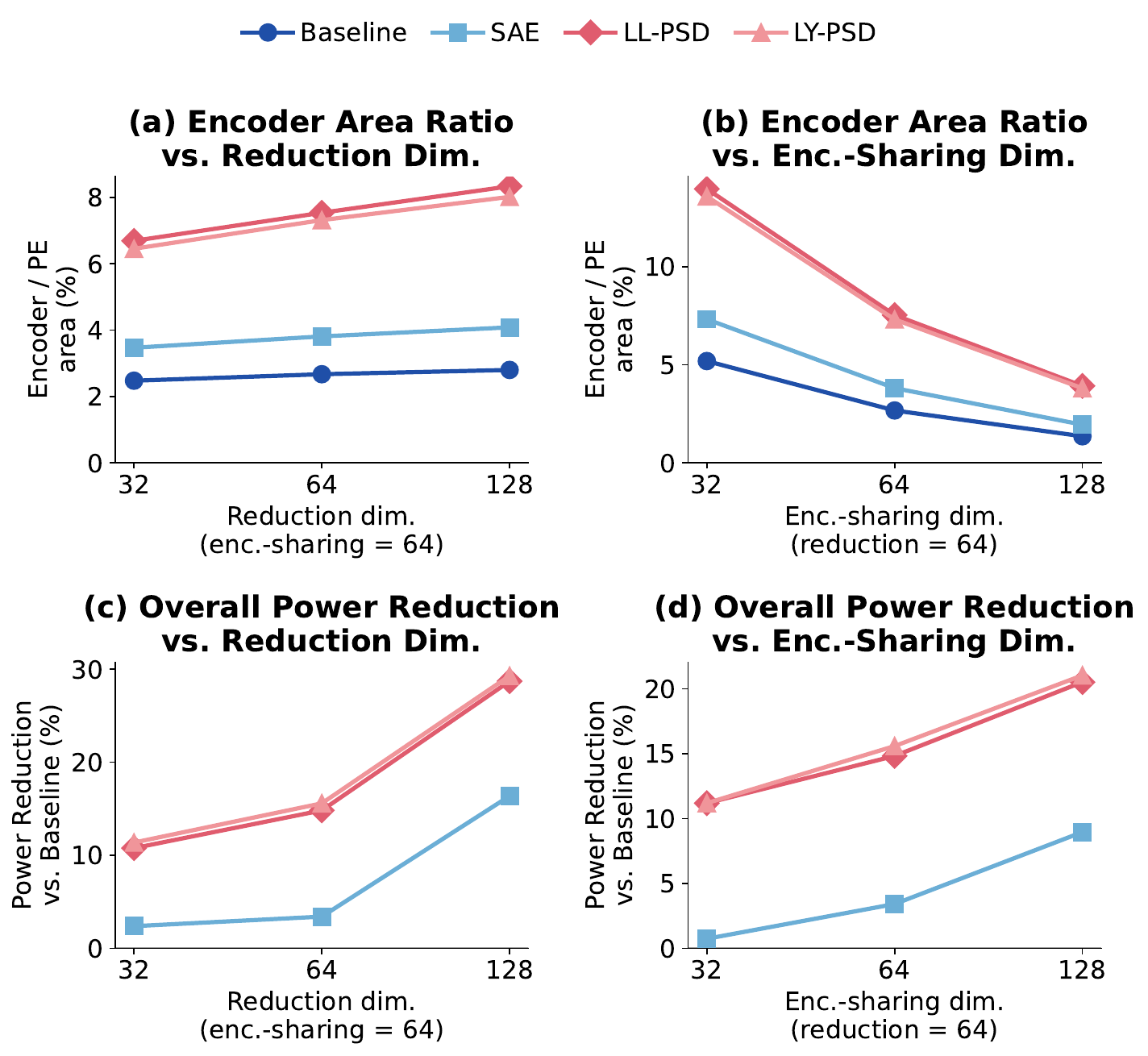}
    \vspace{-4mm}
    \caption{Encoder area ratio and overall power reduction across both reduction and encoder-sharing dimensions (bit cells excluded).}
    \label{fig:scalability}
\end{figure}

\subsection{Scalability across Array Dimensions}

Section~\ref{sec:7.3} already shows the area and power breakdown of each approach. We now verify the scaling trends by sweeping through two orthogonal dimensions, reduction dimension and encoder-sharing dimension, with each dimension configured as 32, 64, or 128. By applying the same synthesis flow as described in Section~\ref{sec:7.3}, Fig.~\ref{fig:scalability} shows the scaling trends of both encoder area ratio and power reduction in both dimensions, with bit cells excluded to isolate the encoders' contributions.

Fig.~\ref{fig:scalability}(a) and (b) show the encoder area ratio across both dimensions. As expected, since only a small portion of circuitry in the encoder is shared by all input pairs, the increase in reduction dimension results in the approximately linear growth of both the reduction tree and the encoder, leading to a nearly constant encoder area ratio. Meanwhile, the outputs of an encoder are shared by all DCIM columns across the encoder-sharing dimension, leading to an inversely proportional trend. Notably, the two trends hold for all four designs.

Fig.~\ref{fig:scalability}(c) and (d) illustrate the overall power reduction vs. baseline across both dimensions. The power reduction of all three compared methods improves with either dimension, while lossy PSD attains the largest (or tied) reduction in every evaluated configuration, followed by lossless PSD within a 1\% difference.

\renewcommand{\arraystretch}{1.05}
\begin{table*}[ht!]
    \centering
    \caption{Evaluations on Neural Network Models}
    \vspace{-2mm}
    \begin{threeparttable}
        \begin{tabularx}{\linewidth}{c||YYY|YYY|cc}
            \thickhline
            \textbf{Models} & \textbf{ResNet-18} & \textbf{ResNet-50} & \textbf{ResNet-101} & \textbf{DeiT-S} & \textbf{DeiT-B} & \textbf{DeiT III-L} & \textbf{\ Llama-3.2 1B\ } & \textbf{\ Llama-3.2 3B\ } \\
            \hline
            \textbf{Architecture} & \multicolumn{3}{c|}{CNN} & \multicolumn{5}{c}{Transformer} \\
            \hline
            \textbf{Tasks} & \multicolumn{6}{c|}{Computer Vision (Image Classification)} & \multicolumn{2}{c}{Natural Language Processing } \\
            \hline
            \textbf{Datasets} & \multicolumn{6}{c|}{ImageNet-1k (Accuracy $\uparrow$, \%)} & \multicolumn{2}{c}{WikiText-2 (Perplexity $\downarrow$)} \\
            \midhline
            \textbf{Baseline}                          & 70.92$\pm$0.10              & 78.46$\pm$0.05              & 80.08$\pm$0.03
                                                       & 77.57$\pm$0.04              & 81.00$\pm$0.02              & 84.65$\pm$0.03
                                                       & 13.48$\pm$0.01              & 10.79$\pm$0.00 \\
            \hline
            \multirow{2}{*}{\textbf{Two's Complement}} & 0.09$\pm$0.02               & 0.11$\pm$0.00               & 0.07$\pm$0.01
                                                       & 0.10$\pm$0.01               & 0.10$\pm$0.01               & 0.11$\pm$0.01
                                                       & (6.05$\pm$0.26)$\times$10$^5$ & (4.40$\pm$0.19)$\times$10$^5$ \\
                                                       & \textcolor{red}{(-70.83$\pm$0.09)} & \textcolor{red}{(-78.35$\pm$0.05)} & \textcolor{red}{(-80.00$\pm$0.03)}
                                                       & \textcolor{red}{(-77.47$\pm$0.05)} & \textcolor{red}{(-80.90$\pm$0.02)} & \textcolor{red}{(-84.54$\pm$0.04)}
                                                       & \textcolor{red}{(+6.05$\pm$0.26)$\times$10$^5$} & \textcolor{red}{(+4.40$\pm$0.19)$\times$10$^5$} \\
            \hline
            \multirow{2}{*}{\textbf{Sign-Magnitude}}   & 0.13$\pm$0.00               & 0.13$\pm$0.00               & 0.12$\pm$0.01
                                                       & 49.62$\pm$1.49              & 69.04$\pm$0.30              & 81.76$\pm$0.10
                                                       & 413.30$\pm$8.64             & 86.75$\pm$1.21 \\
                                                       & \textcolor{red}{(-70.79$\pm$0.10)} & \textcolor{red}{(-78.33$\pm$0.05)} & \textcolor{red}{(-79.95$\pm$0.03)}
                                                       & \textcolor{red}{(-27.96$\pm$1.46)} & \textcolor{red}{(-11.96$\pm$0.32)} & \textcolor{red}{(-2.90$\pm$0.10)}
                                                       & \textcolor{red}{(+399.82$\pm$8.63)} & \textcolor{red}{(+75.96$\pm$1.21)} \\
            \hline
            \multirow{2}{*}{\textbf{CSD}}              & 0.13$\pm$0.01               & 0.12$\pm$0.00               & 0.11$\pm$0.00
                                                       & 59.51$\pm$0.28              & 74.41$\pm$0.11              & 83.02$\pm$0.09
                                                       & 1329.02$\pm$26.12           & 171.80$\pm$4.14 \\
                                                       & \textcolor{red}{(-70.79$\pm$0.11)} & \textcolor{red}{(-78.34$\pm$0.05)} & \textcolor{red}{(-79.97$\pm$0.02)}
                                                       & \textcolor{red}{(-18.06$\pm$0.31)} & \textcolor{red}{(-6.59$\pm$0.12)}  & \textcolor{red}{(-1.63$\pm$0.10)}
                                                       & \textcolor{red}{(+1315.54$\pm$26.11)} & \textcolor{red}{(+161.01$\pm$4.13)} \\
            \hline
            \multirow{2}{*}{\textbf{SAE \cite{SAE}}}   & 0.29$\pm$0.01               & 0.19$\pm$0.01               & 1.57$\pm$0.05
                                                       & 71.82$\pm$0.70              & 78.76$\pm$0.08              & 83.99$\pm$0.08
                                                       & 35.64$\pm$0.22              & 16.07$\pm$0.03 \\
                                                       & \textcolor{red}{(-70.62$\pm$0.11)} & \textcolor{red}{(-78.26$\pm$0.05)} & \textcolor{red}{(-78.50$\pm$0.05)}
                                                       & \textcolor{red}{(-5.76$\pm$0.67)}  & \textcolor{red}{(-2.24$\pm$0.09)}  & \textcolor{red}{(-0.66$\pm$0.09)}
                                                       & \textcolor{red}{(+22.16$\pm$0.22)} & \textcolor{red}{(+5.29$\pm$0.04)} \\
            \hline
            \multirow{2}{*}{\textbf{Lossless PSD}}     & 65.61$\pm$0.51              & 73.83$\pm$0.16              & 68.84$\pm$0.12
                                                       & \textbf{76.70$\pm$0.09}     & \textbf{80.75$\pm$0.05}     & \textbf{84.62$\pm$0.04}
                                                       & 14.65$\pm$0.01              & 11.46$\pm$0.02 \\
                                                       & \textcolor{grn}{(-5.31$\pm$0.44)}  & \textcolor{grn}{(-4.63$\pm$0.12)}  & \textcolor{grn}{(-11.23$\pm$0.10)}
                                                       & \textcolor{grn}{\textbf{(-0.87$\pm$0.12)}} & \textcolor{grn}{\textbf{(-0.25$\pm$0.04)}} & \textcolor{grn}{\textbf{(-0.03$\pm$0.05)}}
                                                       & \textcolor{grn}{(+1.18$\pm$0.01)} & \textcolor{grn}{(+0.68$\pm$0.02)} \\
            \hline
            \multirow{2}{*}{\textbf{Lossy PSD}}        & \textbf{69.89$\pm$0.28}     & \textbf{76.07$\pm$0.08}     & \textbf{78.26$\pm$0.05}
                                                       & 75.46$\pm$0.09              & 80.45$\pm$0.01              & 84.55$\pm$0.04
                                                       & \textbf{13.90$\pm$0.01}     & \textbf{11.10$\pm$0.01} \\
                                                       & \textcolor{grn}{\textbf{(-1.03$\pm$0.21)}} & \textcolor{grn}{\textbf{(-2.39$\pm$0.04)}} & \textcolor{grn}{\textbf{(-1.81$\pm$0.04)}}
                                                       & \textcolor{grn}{(-2.11$\pm$0.11)}  & \textcolor{grn}{(-0.55$\pm$0.03)}  & \textcolor{grn}{(-0.11$\pm$0.06)}
                                                       & \textcolor{grn}{\textbf{(+0.42$\pm$0.01)}}  & \textcolor{grn}{\textbf{(+0.32$\pm$0.00)}} \\
            \thickhline
        \end{tabularx}
        \begin{tablenotes}
            \footnotesize
            \item *The mean values and standard deviations over 5 random seeds are presented.
            \item *Values in parentheses are the percentage point or perplexity differences relative to the baseline.
        \end{tablenotes}
    \end{threeparttable}
    \label{tab:evaluation_on_neural_networks}
    \vspace{-6mm}
\end{table*}

\section{Neural-Network-Level Evaluation} \label{sec:8}
Having established the low-overhead hardware realization of PSD encoding in Section~\ref{sec:7}, we now evaluate its impact on neural-network performance from three perspectives: PSD's effectiveness against conventional signed-digit, sign-magnitude, and independent per-operand encodings (CSD, SAE~\cite{SAE}) across representative CNNs, vision Transformers (ViTs), and language models; its training-free advantage relative to a retraining-based approximate-DCIM baseline on CNNs; and an analysis of the CNN-specific degradation of lossless PSD.
\subsection{Evaluations on Neural Network Models} \label{sec:8.1}
We evaluate the proposed PSD encoding schemes on a set of representative neural network models spanning three architecture families: ResNet-18/50/101, DeiT-S/B, and DeiT III-L for image classification on ImageNet-1k, and Llama-3.2 1B/3B for language modeling on WikiText-2, measured by perplexity. This provides diversity in network structure, model scale, and application domain to assess the encodings' effectiveness.

\subsubsection{Quantization Setup}
We quantize all models to 8-bit weights and activations (W8A8). For CNNs, we sample 1024 images from the training data as the calibration data and adopt a basic per-tensor symmetric min-max quantization scheme. For vision Transformers, we start with the BasePTQ profile provided by PTQ4ViT \cite{PTQ4ViT} and follow all its calibration settings. Finally, for language models, we use a subset of 32 calibration samples from Neural Magic's LLM\_compression\_calibration dataset and the SmoothQuantModifier from llmcompressor \cite{llm_compressor} with a smoothing strength of 0.7 to quantize the model. Linear-layer activations are quantized per token and weights per output channel; in the attention, $Q, K$ and $V$ use per-tensor scales, and the softmax output $P$ uses one scale per query row. Perplexity is measured on the WikiText-2 test split over non-overlapping 2048-token segments. The adopted quantization schemes are selected from commonly used protocols for the corresponding models, and the calibration data is sampled with 5 random seeds (42--46); no PSD-specific optimization is applied, so as to isolate the effectiveness of the encodings alone.

\subsubsection{Dataflow Mapping}
Among all model architectures, we apply the encodings and approximate reduction to every fully-connected (FC), convolutional (CONV), and matrix multiplication (MATMUL) layer within the scope of the quantizer described above: all layers for CNNs, all layers except the patch-embedding layer for ViTs, and all layers except the first and last layers for language models. For FC layers, the weights are directly mapped onto the DCIM macro. For CONV layers, the weights and activations are first arranged by im2col and processed as a normal FC layer. Finally, for MATMUL layers, which correspond to the $QK^T$ and $PV$ operations in the attention layers, the $K$ and $V$ matrices are treated as the weight matrices and mapped onto the macro, whereas the $Q$ and $P$ matrices act as the activations. In addition, the reduction dimension of activation matrices, when odd, is zero-padded to the next even value to ensure operand pairing. Since OR-approximation occurs only at the first adder stage, the approximation error is determined solely by which two operands are paired, and is unaffected by how the reduction dimension is partitioned, as long as each partition has even length. For SAE~\cite{SAE}, the corresponding in-memory swapping behavior is also incorporated to ensure a consistent comparison.

\subsubsection{Experimental Results}
The results are summarized in Table~\ref{tab:evaluation_on_neural_networks}. Overall, the proposed PSD encoding schemes preserve substantially more model performance than all other encoding schemes across all evaluated models. On the CNN models in particular, sign-magnitude, CSD, and SAE~\cite{SAE} all suffer severe accuracy degradation, with performance remaining below 1.6\% across the evaluated models; this demonstrates that digit sparsification alone does not mitigate collision-induced error for CNNs without pairwise consideration, and that only the proposed PSD encodings prevent catastrophic failure in this regime.

On the vision Transformer models, sign-magnitude and CSD already prevent most models from catastrophic failure, and SAE~\cite{SAE}, being originally designed for Transformer-style activations, performs consistently better than both, though still below PSD. On the Llama models, however, sign-magnitude, CSD, and SAE substantially increase the perplexity, whereas PSD limits the increase to at most 1.18.

The two PSD variants exhibit complementary behavior across models, with neither being uniformly superior. Lossless PSD achieves smaller degradation on the vision Transformer models, while lossy PSD performs better on both CNNs and the Llama models. These observations suggest that the relative advantage of each variant depends on the underlying computational characteristics.

\subsection{Comparison with Training-Based Approaches}

\renewcommand{\arraystretch}{1.1}
\begin{table}[t]
    \centering
    \caption{Comparison of Accuracy Loss with Prior Training-Based Work}
    \vspace{-2mm}
    \begin{threeparttable}
        \begin{tabularx}{\linewidth}{c||Y|c|c}
            \thickhline
            \textbf{Config} & \textbf{reported by} \cite{Heter} & \textbf{Lossless PSD} & \textbf{Lossy PSD} \\
            \midhline
            ResNet-20 @ CIFAR-10 & 0.44\% & 0.93\% & \textbf{0.10\%} \\
            \hline
            ResNet-20 @ CIFAR-100 & 0.96\% & 1.69\% & \textbf{0.32\%} \\
            \hline
            ResNet-18 @ CIFAR-100 & 0.99\% & 0.99\% & \textbf{0.29\%} \\
            \hline
            ResNet-18 @ Tiny-ImageNet & 0.98\% & \textbf{0.35\%} & 0.71\% \\
            \hline
            ResNet-50 @ CIFAR-100 & 1.00\% & 0.82\% & \textbf{0.39\%} \\
            \hline
            ResNet-50 @ Tiny-ImageNet & 0.97\% & \textbf{0.84\%} & 1.19\% \\
            \thickhline
        \end{tabularx}
        \begin{tablenotes}
            \footnotesize
            \item *The PSD results were obtained from a single run (seed 42)
        \end{tablenotes}
    \end{threeparttable}
    \label{tab:matching}
\end{table}

To provide a quantitative comparison against retraining-based approximate-DCIM methods, we compare against \cite{Heter}, a representative circuit-level approach. Its framework searches over several candidate approximate circuits---including the OR-based one adopted in this work---and further recovers accuracy through model fine-tuning, making it a strong representative of the retraining-based category. Rather than reproducing the costly per-candidate retraining of \cite{Heter} on the large-scale ImageNet-1k setup used in Table~\ref{tab:evaluation_on_neural_networks}, we evaluate PSD under six model-dataset configurations matched to \cite{Heter}. As shown in Table~\ref{tab:matching}, despite requiring no retraining, lossy PSD matches or outperforms \cite{Heter} in five of the six configurations, and lossless PSD outperforms or ties \cite{Heter} in four. Notably, lossless PSD outperforms lossy PSD on both Tiny-ImageNet configurations, deviating from the general CNN trend observed in Table~\ref{tab:evaluation_on_neural_networks}.

\subsection{Analysis of CNN-Specific Degradation} \label{sec:8.3}
Table~\ref{tab:evaluation_on_neural_networks} shows that lossless PSD degrades CNNs considerably more than lossy PSD, with an $11.23$ percentage-point (pp) loss on ResNet-101. Since the encoding is identical across these models, the encoding alone does not account for this variation.

For a pair of activations sharing $n_{tz}$ trailing zeros, lossless PSD leaves a collision scaled by $2^{n_{tz}}$, whereas lossy PSD shifts one operand by one LSB. Either error is counted in LSBs and scaled by the quantization step $\Delta$. Under the per-tensor min-max quantization in Section~\ref{sec:8.1}, $\Delta$ is set by the largest magnitude over all input channels. We therefore hypothesize that activations in channels with relatively narrow dynamic ranges are represented by small quantized integers under per-tensor quantization, making collision-induced errors more significant relative to their magnitudes. Since a pair is the smallest unit on which PSD operates, we test the hypothesis with an oracle per-pair quantization: one calibrated scale per pair of adjacent operands along the reduction dimension, with each pair's partial product rescaled before accumulation.

As shown in Table~\ref{tab:quant}, the collision rate changes by less than 0.7\,pp and the exact-arithmetic baseline rises by only 0.23/0.88/0.43\,pp, yet the loss relative to each scheme's own baseline drops from 1.03/2.39/1.81 to 0.24/0.54/0.25\,pp for lossy PSD and from 5.31/4.63/11.23 to 1.79/1.43/1.20\,pp for lossless PSD, substantially reducing the unusually large degradation observed on ResNet-101.

Although per-pair quantization is not directly compatible with a conventional integer dot-product datapath without additional scaling hardware, this diagnostic experiment suggests that quantization granularity contributes substantially to the accuracy degradation of PSD on CNNs.

\renewcommand{\arraystretch}{1.1}
\begin{table}[t]
    \centering
    \caption{Effect of Different Quantization Schemes on CNNs}
    \vspace{-2.5mm}
    \begin{threeparttable}
        \begin{tabularx}{\linewidth}{w{c}{1em}|c||Y|Y|Y}
            \thickhline
            \multicolumn{2}{Y}{\textbf{Model}} & \textbf{ResNet-18} & \textbf{ResNet-50} & \textbf{ResNet-101} \\
            \thickhline
            \multicolumn{5}{c}{\textbf{Per-Tensor Quantization}} \\
            \midhline
            \multicolumn{2}{c||}{\textbf{Collision Rate}} & 10.02$\pm$0.04\% & 6.77$\pm$0.01\% & 6.08$\pm$0.01\% \\
            \hline
            \multirow{5}{*}{\rotatebox[origin=c]{90}{\textbf{Accuracy(\%)}}} & Baseline & 70.92$\pm$0.10 & 78.46$\pm$0.05 & 80.08$\pm$0.03 \\
            \cline{2-5}
            & \multirow{2}{*}{Lossless PSD} & 65.61$\pm$0.51 & 73.83$\pm$0.16 & 68.84$\pm$0.12 \\
            &  & (-5.31$\pm$0.44) & (-4.63$\pm$0.12) & (-11.23$\pm$0.10) \\
            \cline{2-5}
            & \multirow{2}{*}{Lossy PSD} & 69.89$\pm$0.28 & 76.07$\pm$0.08 & 78.26$\pm$0.05 \\
            &  & (-1.03$\pm$0.21) & (-2.39$\pm$0.04) & (-1.81$\pm$0.04) \\
            \thickhline
            \multicolumn{5}{c}{\textbf{Per-Pair Quantization}} \\
            \midhline
            \multicolumn{2}{c||}{\textbf{Collision Rate}} & 9.34$\pm$0.01\% & 6.76$\pm$0.00\% & 6.23$\pm$0.00\% \\
            \hline
            \multirow{5}{*}{\rotatebox[origin=c]{90}{\textbf{Accuracy(\%)}}} & Baseline & 71.15$\pm$0.04 & 79.34$\pm$0.03 & 80.51$\pm$0.04 \\
            \cline{2-5}
            & \multirow{2}{*}{Lossless PSD} & 69.36$\pm$0.06 & 77.91$\pm$0.09 & 79.31$\pm$0.12 \\
            &  & (-1.79$\pm$0.07) & (-1.43$\pm$0.11) & (-1.20$\pm$0.11) \\
            \cline{2-5}
            & \multirow{2}{*}{Lossy PSD} & 70.91$\pm$0.08 & 78.80$\pm$0.03 & 80.27$\pm$0.05 \\
            &  & (-0.24$\pm$0.11) & (-0.54$\pm$0.03) & (-0.25$\pm$0.07) \\
            \thickhline
        \end{tabularx}
        \begin{tablenotes}
            \footnotesize
            \item *Collision rate: ratio of unavoidable collisions
        \end{tablenotes}
    \end{threeparttable}
    \label{tab:quant}
\end{table}

\section{Conclusion} \label{sec:9}
In this work, we proposed pairwise signed-digit (PSD) encoding for error mitigation in OR-approximated SRAM-based digital compute-in-memory (DCIM). By exploiting the pairwise structure of operand representations, PSD mitigates collision-induced approximation error while preserving the hardware advantage of OR-based reduction. We developed lossless and lossy PSD variants, established their structural properties, and derived analytical characterizations. We further reformulated the encoders into hardware-friendly bit-serial realizations. Experimental results showed that PSD preserves model performance substantially better than prior encoding-based work while achieving favorable hardware efficiency with modest encoder overhead. Despite requiring no gradient-based retraining, weight updates, or model-specific hardware search, PSD achieves accuracy competitive with a representative retraining-based approach \cite{Heter}, matching or outperforming it in the majority of evaluated configurations. Overall, PSD improves the accuracy-efficiency tradeoff of encoding-based error mitigation for OR-approximated DCIM without in-memory modification, extending the practical reach of such mitigation from classification-only settings to language modeling.
\appendices
\section{Proof of Lemma 1} \label{apd:lemma1}
First, we show that the number of trailing zeros is invariant across all signed-digit representations of a nonzero integer $S$. Suppose there are two representations of $S$ with $p$ and $q$ trailing zeros, where $p\ne q$.
\begin{gather*}
S=\sum_{i=0}^{n-1}a_i\cdot2^i=\sum_{i=0}^{n-1}b_i\cdot2^i,\\
a_i=0\text{ for }i<p, a_p\ne0,\quad b_i=0\text{ for }i<q, b_q\ne0.
\end{gather*}
Without loss of generality, assume $p>q$. Subtracting the two representations gives
\[
2^p\sum_{i=p}^{n-1}(a_i-b_i)2^{i-p}=\sum_{i=0}^{p-1}b_i\cdot2^i=2^q\sum_{i=q}^{p-1}b_i\cdot2^{i-q}.
\]
The inner sum on the right-hand side is odd because $b_q\ne0$. Hence, the right-hand side is divisible by $2^q$ but not by $2^{q+1}$, and therefore cannot be divisible by $2^p$ since $p>q$, contradicting the left-hand side. Therefore, the number of trailing zeros is invariant across all signed-digit representations of a nonzero integer.

Now, if two nonzero integers $x$ and $y$ both have $m$ trailing zeros, in any signed-digit representation, their digits below the $m$-th position must be zero and their $m$-th digits must be nonzero. Therefore, a collision at the $m$-th digit is unavoidable.

\section{Mathematical Induction of Theorem~\ref{thm:1}} \label{apd:thm1}
\textit{\textbf{Base case ($n=3$):}} Among the integers in the range $[1,2^2-1]$, $1$ and $3$ have no trailing zeros, while $2$ has one trailing zero. Hence, the pairs satisfying $t(x)<t(y)$ are $(1,2)$ and $(3,2)$.

For these pairs, collision-free signed-digit representations of length $3$ can be constructed by (0 0 1)$_\mathrm{SD}$, (0 1 0)$_\mathrm{SD}$ for (1, 2) and (1 0 -1)$_\mathrm{SD}$, (0 1 0)$_\mathrm{SD}$ for (3, 2). Both pairs are collision-free, establishing the base case.

\textit{\textbf{Inductive hypothesis:}} Let $x'$ and $y'$ be two positive $k$-bit signed integers in the range $[1,2^{k-1}-1]$. If they have different numbers of trailing zeros, a collision-free pair of length-$k$ signed-digit representations exists.

\textit{\textbf{Inductive step:}} Let $x$ and $y$ be two positive $(k+1)$-bit signed integers in the range $[1,2^k-1]$. Then, the $k$-th bits of $x$ and $y$ are always $0$. The $(k-1)$-th bits can be expressed individually as $x=x_{k-1}2^{k-1}+x'$ and $y=y_{k-1}2^{k-1}+y'$, where $x_{k-1}$ and $y_{k-1}$ denote the $(k-1)$-th bits of $x$ and $y$, respectively, and $x'$ and $y'$ are nonnegative $k$-bit signed integers. Since removing the MSB from a positive number does not affect the trailing zeros, $t(x')=t(x)< t(y)=t(y')$ whenever $x'y'\ne 0$.

We then show that a pair of length-$k$ collision-free signed-digit representations exists for $x'$ and $y'$. If $x'y'=0$, no collision occurs in any possible signed-digit representation pair. Otherwise, since $t(x')<t(y')$, the inductive hypothesis guarantees the existence of a collision-free pair of length-$k$ signed-digit representations.

\enlargethispage{\baselineskip}

We then construct a collision-free pair for $x$ and $y$ from the collision-free pair of $x'$ and $y'$, whose digits are denoted as $x'_i$ and $y'_i$. Consider the following length-$(k+1)$ signed-digit representation pair,
\begin{align*}
    x=&\ (\alpha_k\ \alpha_{k-1}\ x'_{k-2}\ \cdots\ x'_0)_\text{SD},\\
    y=&\ (\beta_k\ \beta_{k-1}\ y'_{k-2}\ \cdots\ y'_0)_\text{SD}.
\end{align*}
Among the representations, let $2\alpha_k+\alpha_{k-1}=x_{k-1}+x'_{k-1}=\alpha$ and $2\beta_k+\beta_{k-1}=y_{k-1}+y'_{k-1}=\beta$.
Note that, since a length-$k$ representation whose top digit is $-1$ represents a negative value, and $x'$ and $y'$ are nonnegative, $x'_{k-1},y'_{k-1}\ge0$. We then distinguish the following cases according to $\alpha$ and $\beta$.\\
\textbf{Case 1:} $\alpha\beta=0$, $(\alpha,\beta)=(1,2)$, or $(\alpha,\beta)=(2,1)$. The assignment $\alpha_k=\lfloor\alpha/2\rfloor$, $\beta_k =\lfloor\beta/ 2\rfloor$, $\alpha_{k-1}=\alpha-2\alpha_k$, and $\beta_{k-1} =\beta-2\beta_k$
makes the pair collision-free.\\
\textbf{Case 2:} $(\alpha,\beta)=(1,1)$. Directly assigning $\alpha_k=\beta_k=0$ and $\alpha_{k-1}=\beta_{k-1}=1$ results in a collision at $(k-1)$-th digit. Instead, we transform the collision bit into collision-free digits. Let $i$ and $j$ denote the numbers of consecutive zeros from $x'_{k-2}$ and $y'_{k-2}$ to $x'_0$ and $y'_0$, respectively, i.e.,
\begin{align*}
    x'_{k-2}=x'_{k-3}=\cdots=x'_{k-i-1}&=0, &x'_{k-i-2}\ne 0,\\
    y'_{k-2}=y'_{k-3}=\cdots=y'_{k-j-1}&=0, &y'_{k-j-2}\ne 0.
\end{align*}
If an operand has no nonzero digit below the $(k-1)$-th position, we set its count to $k-1$. Without loss of generality, we may assume $i<j$. Then, if $x'_{k-i-2}=1$, the original pair
\begin{align*}
    x&=\ (0\ \ 1\ \ 0\ \ 0\ \cdots\ \ 0\ \ 1\ \ x'_{k-i-3}\ \cdots\ x'_0)_\text{SD},\\
    y&=\ (0\ \ 1\ \ 0\ \ 0\ \cdots\ \ 0\ \ 0\ \ y'_{k-i-3}\ \cdots\ y'_0)_\text{SD}
\end{align*}
can be transformed into a collision-free pair
\begin{align*}
    x=&\ (1\ \ 0\ \text{-}1\ \text{-}1\ \cdots\ \text{-}1\ \ x'_{k-i-3}\ \cdots\ x'_0)_\text{SD},\\
    y=&\ (0\ \ 1\ \ 0\ \ 0\ \cdots\ \ 0\ \ y'_{k-i-3}\ \cdots\ y'_0)_\text{SD}.
\end{align*}
If $x'_{k-i-2}=-1$, a collision-free pair can be constructed as
\begin{align*}
    x=&\ (0\ \ 0\ \ 1\ \ 1\ \cdots\ \ 1\ \ x'_{k-i-3}\ \cdots\ x'_0)_\text{SD},\\
    y=&\ (0\ \ 1\ \ 0\ \ 0\ \cdots\ \ 0\ \ y'_{k-i-3}\ \cdots\ y'_0)_\text{SD}.
\end{align*}
\textbf{Case 3:} $(\alpha,\beta)=(2,2)$. Since $x'_{k-1}$ and $y'_{k-1}$ are digits of a collision-free pair, $x'_{k-1}+y'_{k-1}\le1$. Therefore, this case is impossible.

At least one length-$(k+1)$ signed-digit representation pair can be constructed in each case. Eventually, by mathematical induction, the proof is completed.

\section{Characterizing $\mathbbm{E}[\mathcal{E}_{b_a,b_p}^{(i)}\mid \mathcal{C}_{b_a}]=0.25$} \label{apd:error}
Let $\mathcal{P}^{(2i)}_{b_a}[b_p]$ and $\mathcal{P}^{(2i+1)}_{b_a}[b_p]$ denote the $b_p$-th bits of the two's-complement partial products. Then,
\[
\mathcal{E}^{(i)}_{b_a,b_p}=(\mathcal{P}^{(2i)}_{b_a}[b_p]+\mathcal{P}^{(2i+1)}_{b_a}[b_p])-(\mathcal{P}^{(2i)}_{b_a}[b_p]\ |\ \mathcal{P}^{(2i+1)}_{b_a}[b_p]).
\]
Thus, $\mathcal{E}^{(i)}_{b_a,b_p}=1$ if and only if the two partial-product bits collide, and $0$ otherwise.

Conditioned on $\mathcal{C}_{b_a}$, both activation digits are nonzero. Moreover, $\mathcal{P}^{(j)}_{b_a}[b_p]=1$ occurs when either $A_j[b_a]=1,W_j[b_p]=1$ or $A_j[b_a]=-1,W_j[b_p]=0$. Therefore,
\begin{align*}
\mathbbm{E}[\mathcal{E}_{b_a,b_p}^{(i)}\mid \mathcal{C}_{b_a}]
=&\Big[P(A_{2i}[b_a]=1\mid \mathcal{C}_{b_a})P_w^{q_w,b_p}(1)\\
&\ +P(A_{2i}[b_a]=-1\mid \mathcal{C}_{b_a})P_w^{q_w,b_p}(0)\Big]\\
\cdot&\Big[P(A_{2i+1}[b_a]=1\mid \mathcal{C}_{b_a})P_w^{q_w,b_p}(1)\\
&\ +P(A_{2i+1}[b_a]=-1\mid \mathcal{C}_{b_a})P_w^{q_w,b_p}(0)\Big].
\end{align*}
Using the bit-level symmetry of the weight distribution, $P_w^{q_w,b_p}(0)=P_w^{q_w,b_p}(1)=0.5$, we obtain
\[
\mathbbm{E}[\mathcal{E}_{b_a,b_p}^{(i)}\mid\mathcal{C}_{b_a}]=[P_w^{q_w,b_p}(1)]^2=0.25.
\]

\section*{Acknowledgment}
\footnotesize
\textbf{AI-Use Disclosure:} The authors used Claude for text polishing and assistance in writing Python scripts for figure and plot generation. All generated code and figures were reviewed and verified by the authors, who bear full responsibility for the paper.

\ifCLASSOPTIONcaptionsoff
  \newpage
\fi



\bibliographystyle{IEEEtran}
\bibliography{bibtex/bib/refs}
\vspace{-10mm}
%



%
\begin{IEEEbiography}[{\includegraphics[width=1in,height=1.25in,clip,keepaspectratio]{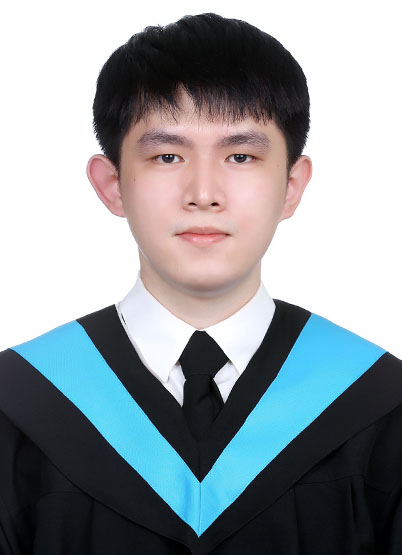}}]{Jiing-Ping Wang (Student Member, IEEE)}
received his B.S. degree in computer science from the National Yang Ming Chiao Tung University, Hsinchu, Taiwan, in 2022. He is currently pursuing the
Ph.D. degree in the Graduate Institute of Electronics Engineering, National Taiwan University, Taipei, Taiwan. His research interests include robotics, efficient machine learning, and VLSI implementation of DSP algorithms.
\end{IEEEbiography}
\vspace{-10mm}
\begin{IEEEbiography}[{\includegraphics[width=1in,height=1.25in,clip,keepaspectratio]{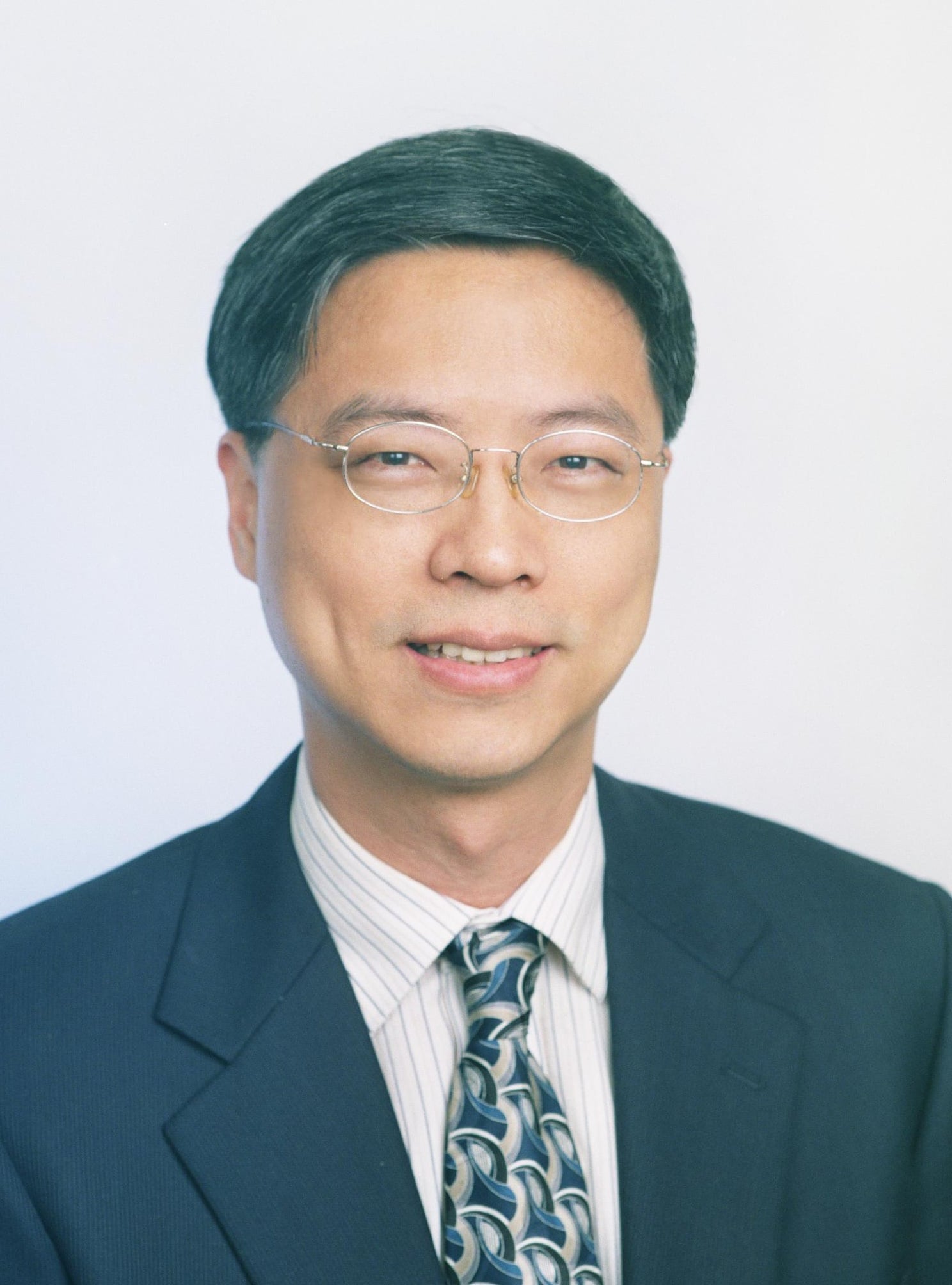}}]{An-Yeu (Andy) Wu (Fellow, IEEE)}
received the B.S. degree in electrical engineering from National Taiwan University (NTU) in 1987 and the M.S. and Ph.D. degrees in electrical engineering from the University of Maryland, College Park, in  1992 and 1995, respectively. In August 2000, he joined the Faculty of the Department of Electrical Engineering and the Graduate Institute of Electronics Engineering, NTU, where he is currently a Distinguished Professor. His current research interests include low-power/high-performance VLSI architectures and IC designs for DSP/communication/AI applications, and adaptive/bio-medical signal processing. From 2020 to 2021, he served as the Editor-in-Chief (EiC) for IEEE Journal on Emerging and Selected Topics in Circuits and Systems (JETCAS). He currently serves as President of IEEE Circuits and Systems Society (CASS).
\end{IEEEbiography}





\end{document}